\documentclass[a4paper,11pt]{article}
\usepackage{jheppub}
\usepackage{amsmath,amssymb,mathtools,bm}
\usepackage{physics}
\usepackage{microtype}
\usepackage{xcolor}
\usepackage{booktabs}
\usepackage{mathrsfs}
\usepackage{tikz}
\usepackage{float}
\usetikzlibrary{
  decorations.pathmorphing,
  decorations.markings,
  arrows.meta
}
\hypersetup{colorlinks=true,linkcolor=blue!55!black,citecolor=blue!55!black,urlcolor=blue!55!black}

\newcommand{\eps}{\varepsilon}

\newcommand{\cO}{\mathcal O}
\newcommand{\cC}{\mathcal C}
\newcommand{\p}{\partial}
\newcommand{\ii}{\mathrm i}

\title{Massive scattering amplitudes from Carroll CFT}
\author[1,2]{Sudipta Dutta}
\affiliation[1]{School of Physical Sciences,\\
National Institute of Science Education and Research (NISER),\\
Bhubaneswar, Odisha, India}
\affiliation[2]{Physique Théorique et Mathématique,\\
Université Libre de Bruxelles (ULB)\\
and International Solvay Institutes, Brussels, Belgium}

\abstract{ We study massive scattering amplitudes in the framework of
Carrollian holography in three-dimensional Minkowski spacetime.
Using a complex parametrisation of the momentum shell, we construct
Carrollian primary operators associated with massive spinning
particles and establish how their scaling dimensions and boost
charges are determined by the mass and helicity of the corresponding
bulk particles. We develop a prescription for expressing scattering
amplitudes as Carrollian correlation functions and illustrate it
through three-point amplitudes involving scalars, Maxwell--Chern--Simons
gauge bosons and gravitons in topologically massive gravity.
We further consider four-point scalar amplitudes mediated by
scalar and spin-one exchange, demonstrating how the bulk dynamics
are encoded in functions of Carrollian cross-ratios. These results
provide a unified framework for describing massive and massless
scattering in terms of Carrollian correlators at null infinity.

}

\begin{document}
\maketitle

\newpage
 
\section{Introduction}
\label{sec:introduction}

One of the principal objectives of holography in asymptotically
flat spacetimes is to formulate gravitational scattering in terms
of observables of a lower-dimensional theory. The $\mathcal S$-matrix
is particularly well suited to this purpose. Since it describes
transitions between asymptotic states, it is intrinsically defined
in terms of data at the boundary of spacetime. In this respect,
the $\mathcal S$-matrix plays a role analogous to that of boundary
correlation functions in the AdS/CFT correspondence. A natural
starting point for a bottom-up approach to flat-space holography
is therefore to identify a boundary theory whose correlation
functions encode the bulk $\mathcal S$-matrix
\cite{Polchinski:1999ry,Giddings:1999qu}.

An important guiding principle in identifying such a theory is
provided by the symmetries of the gravitational $\mathcal S$-matrix.
In the presence of gravity, the Poincar\'e symmetry of Minkowski
spacetime is enhanced at null infinity to the infinite-dimensional
Bondi--van der Burg--Metzner--Sachs (BMS) group
\cite{Bondi:1962px,Sachs:1962wk}. The gravitational $\mathcal S$-matrix
is invariant under a diagonal subgroup of the BMS groups acting
at past and future null infinity, identified through appropriate
matching conditions across spatial infinity \cite{Strominger:2013jfa}.
A remarkable consequence of this symmetry is that the associated
Ward identities are equivalent to soft graviton theorems, thereby
relating the symmetry structure of gravity to the universal
infrared behaviour of gravitational scattering amplitudes.
Together with gravitational memory effects, these relations
constitute the so-called infrared triangle, which has played
a central role in shaping modern approaches to flat-space
holography \cite{Strominger:2017zoo}.

The connection between soft graviton theorems and Ward identities
suggests that the infrared structure of gravitational scattering
may admit a natural interpretation in terms of the symmetry
generators and operator insertions of a lower-dimensional field
theory. A concrete realisation of this idea is provided by
celestial holography. The starting point is the observation that
the four-dimensional Lorentz group acts as the global conformal
group on the two-dimensional celestial sphere. This motivates
a reformulation of the four-dimensional $\mathcal S$-matrix in
terms of correlation functions of a two-dimensional conformal
field theory living on the celestial sphere
\cite{Pasterski:2016qvg,Pasterski:2017kqt}.
To make this conformal structure manifest, scattering amplitudes
are expressed in a basis of conformal primary wavefunctions,
a change of basis that amounts to a Mellin transformation of
the external energies for massless particles. Remarkably, this
reformulation also provides a two-dimensional interpretation
of the infinite-dimensional BMS symmetries of the gravitational
$\mathcal S$-matrix. Supertranslations and superrotations are
realised through celestial currents and the stress tensor,
respectively, with the corresponding soft graviton theorems
taking the form of Ward identities of the celestial CFT
\cite{Pasterski:2021rjz,Raclariu:2021zjz,McLoughlin:2022ljp,Donnay:2023mrd}.

A related approach, known as Carrollian holography, builds on
the observation that the BMS group admits a natural realisation
as the conformal Carroll group in one lower dimension. This equivalence has a geometric origin. In $D$-dimensional Minkowski spacetime, the metric in retarded Bondi coordinates takes the form
\begin{equation}
 ds^2=-du^2-2du\,dr+r^2\gamma_{AB}dx^A dx^B,
\end{equation}
where $\gamma_{AB}$ is the metric on the unit $(D-2)$-sphere. Upon performing a conformal compactification with conformal factor $\Omega=1/r$, the pullback of the rescaled metric to future null infinity is degenerate and is given by $h=0.du^2+\gamma_{AB}dx^A dx^B$, with kernel generated by $n=\partial_u$. The pair $(h,n)$ defines a Carrollian structure on $\mathscr{I}^+$. The BMS transformations preserve this structure up to the correlated conformal rescalings $h\to e^{2\lambda}h$ and $n\to e^{-\lambda}n$ \cite{Duval:2014uva}. The intrinsic Carrollian geometry of null infinity thus motivates
a codimension-one approach to flat-space holography, in which bulk
scattering amplitudes are encoded in correlation functions of a
Carrollian CFT defined on null infinity. In contrast to the celestial
description, the Carrollian framework retains the null time coordinate
$u$ as an additional argument of the boundary correlation functions.

For massless particles, this distinction is particularly transparent
at the level of the integral transformation relating scattering
amplitudes to boundary correlators. The Mellin transformation
underlying the celestial construction is supplemented by a Fourier
phase conjugate to the energy of each external particle, giving rise
to the so-called modified Mellin transformation
\cite{Banerjee:2018gce,Bagchi:2022emh,Donnay:2022wvx}.
More precisely, parametrising the massless momenta as
$p_i^\mu=\omega_i q^\mu(x_i^A)$, where
$q^\mu=(1,\hat{\boldsymbol{x}})$ is a future-directed null vector
and $\omega_i>0$, the corresponding Carrollian correlation function
is given by
\begin{equation}
 \left\langle\prod_{i=1}^{n}
 \mathcal O^{\sigma_i}_{\Delta_i}(u_i,x_i^A)\right\rangle
 =\left(\prod_{i=1}^{n}\int_0^\infty
 d\omega_i\,\omega_i^{\Delta_i-1}
 e^{i\sigma_i\omega_i u_i}\right)
 \mathcal M_n(\{\omega_i q_i,\sigma_i\}),
 \label{eq:intro_massless_transform}
\end{equation}
where $\mathcal M_n$ denotes the momentum-space scattering amplitude,
including the momentum-conserving delta function, and
$\sigma_i=\pm1$ distinguishes the positive- and negative-frequency
sectors associated with the outgoing and incoming particles,
respectively. The Mellin weights $\Delta_i$ are identified with
the scaling dimensions of the corresponding Carrollian primary
operators, which, for spinning particles, carry additional quantum
numbers under spatial rotations.

The modified Mellin transformation admits a natural interpretation
from the bulk perspective. In the plane-wave representation of a
scattering amplitude, each external leg is associated with a solution
of the free bulk equations of motion. For a massless scalar, applying
the modified Mellin transformation to an external plane wave yields
the Carrollian primary wavefunction
\begin{equation}
 \begin{split}
 \Psi^\sigma_\Delta(X;u,x^A)
 &=\int_0^\infty d\omega\,\omega^{\Delta-1}
 e^{i\sigma\omega(u+q\cdot X)-\epsilon\omega}\\
 &=\frac{\Gamma(\Delta)}
 {[\epsilon-i\sigma(u+q\cdot X)]^\Delta},
 \qquad \epsilon\to0^+.
 \end{split}
 \label{eq:intro_massless_wavefunction}
\end{equation} 
Since $q^2=0$, the wavefunction satisfies the massless
Klein--Gordon equation in its bulk argument. It also intertwines
the bulk Poincar\'e transformations with the global conformal
Carroll transformations of its boundary arguments. Moreover,
its singular locus, $u+q\cdot X=0$, describes the cut of future
null infinity by the future light cone of the bulk point $X$.
It thus provides a natural notion of a bulk-to-boundary propagator
in Minkowski spacetime. 
The Carrollian primary wavefunctions introduced above also admit
a natural application to bulk reconstruction, in analogy with
the HKLL prescription in AdS/CFT
\cite{Hamilton:2006az,Hamilton:2006fh}. Indeed, the modified
Mellin transformation relating momentum-space oscillators to
Carrollian primary operators can be inverted to express a free
massless scalar field as a smearing of boundary operators over
null infinity,
\begin{equation}
	\Phi(X)\propto\sum_{\sigma=\pm1}
	\int_{\mathbb R\times S^{D-2}}du\,d\Omega_{D-2}\,
	\Psi^{-\sigma}_{D-1-\Delta}(X;u,x^A)
	\mathcal O^\sigma_\Delta(u,x^A).
	\label{eq:intro_hkll}
\end{equation}
The smearing kernel is thus furnished by the same family of
Carrollian primary wavefunctions that describe the external
legs of scattering amplitudes, with the complementary scaling
dimension fixed by the Lorentz-invariant on-shell integration
measure.
Equation \eqref{eq:intro_hkll} therefore expresses a local bulk
field as a smearing of Carrollian boundary operators over null infinity. The wavefunction in \eqref{eq:intro_massless_wavefunction}
can be viewed as a retarded-time-dependent generalisation of
the familiar conformal primary wavefunction of celestial
holography, which was also obtained from a large-radius limit
of AdS in \cite{PipolodeGioia:2022exe}. A similar limiting
procedure applied to AdS bulk-to-boundary propagators and
Witten diagrams provides an independent derivation of the
Carrollian bulk-to-boundary propagators and the associated
correlation functions \cite{Bagchi:2023fbj,Alday:2024yyj}.
The massless Carrollian dictionary can alternatively be
established directly in Minkowski spacetime by extrapolating
bulk fields and their correlation functions to null infinity.A complementary perspective emerges from the path-integral
formulation of flat-space holography
\cite{Kim:2023qbl,Kraus:2024gso,Kraus:2025wgi,Isen:2026xoc}.
In this approach, the bulk-to-boundary propagators arise
from imposing suitable asymptotic boundary conditions on the
bulk fields, and the resulting path integral serves as a
generating functional for Carrollian boundary correlators
directly related to the bulk $\mathcal S$-matrix.

The identification of Carrollian primary wavefunctions as
bulk-to-boundary propagators naturally leads to a position-space
diagrammatic prescription for computing Carrollian correlation
functions, analogous to that of Witten diagrams in AdS/CFT.
For instance, the Carrollian correlator associated with a
non-derivative contact interaction can be expressed as a single
bulk integral of the product of the corresponding bulk-to-boundary
propagators,
\begin{equation}
 G_n(u_i,x_i^A)\propto \int d^D X\,
 \prod_{i=1}^n\Psi^{\sigma_i}_{\Delta_i}(X;u_i,x_i^A).
\end{equation}
More generally, exchange diagrams are constructed by connecting
the interaction vertices through the appropriate bulk Feynman
propagators, with the external legs represented by Carrollian
primary wavefunctions. 
This relation between boundary correlation functions and bulk
scattering amplitudes has been explored extensively in recent
years \cite{Banerjee:2019prz,Bagchi:2023cen,Mason:2023mti,Nguyen:2023miw,Stieberger:2024shv,Ruzziconi:2024zkr,Marotta:2024sce,Liu:2024nfc,Chakrabortty:2024bvm,Adamo:2025bfr,Banerjee:2025oyu,Navarro:2025xln,Ammon:2025avo,Nenmeli:2026ket,Long:2026xsf,Navarro:2026rna,Eden:2026ulx}.
Related developments include investigations into quantisation
and the structure of Hilbert spaces in flat-space holography
\cite{Kulp:2024scx,Berenstein:2025tts}, as well as the formulation
of soft theorems within the Carrollian framework
\cite{Saha:2023hsl,Bagchi:2024gnn}.
Considerable effort has also been devoted to constructing explicit
boundary theories, both through suitable limits of ABJM theory
\cite{Lipstein:2025jfj,Bagchi:2026emg} and through the development
of Carrollian Lagrangians encoding massless scattering amplitudes
\cite{Opreij:2026bdx,deBoer:2026zlb,Bagchi:2026bka,Drummond:2026ogd}.
These developments have also prompted investigations into the
locality of the holographic dual \cite{Cotler:2025npu}.
More broadly, interacting Carrollian field theories and their
quantum properties have been studied in
\cite{Bagchi:2019xfx,deBoer:2021jej,Banerjee:2023jpi,Cotler:2024xhb}.The treatment of massive fields in Carrollian holography has also received recent attention in \cite{Melton:2026tdw,Zheng:2026onv,Bagchi:2026tww,Chen:2026ldm}. An alternate proposal for the S-matrix as boundary correlator was proposed in \cite{Jain:2023fxc}.

The representation-theoretic content of the above construction is particularly
useful for its extension to massive particles. The global conformal Carroll
algebra in $d$ spacetime dimensions is isomorphic to the Poincar\'e algebra
in $(d+1)$ dimensions,
\begin{equation}
 \mathfrak{ccarr}^{\mathrm{glob}}_d
 \cong \mathfrak{iso}(d,1)
 =\mathfrak{so}(d,1)\ltimes\mathbb R^{d+1}.
 \label{eq:intro_global_isomorphism}
\end{equation}
The conformal Carroll generators consist of spatial translations $P_a$,
rotations $J_{ab}$, dilatation $\mathcal D$, spatial special conformal
transformations $K_a$, time translation $H$, Carroll boosts $B_a$, and
temporal special conformal transformation $K_u$, where $a=1,\ldots,d-1$.
Their identification with the bulk Poincar\'e generators can be expressed as
\begin{equation}
 \begin{aligned}
 \{P_a,J_{ab},\mathcal D,K_a\}
 &\longleftrightarrow
 \{J_{+a},J_{ab},J_{+-},-2J_{-a}\},\\
 \{H,B_a,K_u\}
 &\longleftrightarrow
 \{P_-,-P_a,2P_+\}.
 \end{aligned}
 \label{eq:intro_generator_map}
\end{equation}
Thus, the spatial conformal generators correspond to the bulk Lorentz
algebra, while the abelian ideal generated by $(H,B_a,K_u)$ corresponds
to bulk translations.

In general dimensions a Carrollian primary is typically characterised by its transformation under the stabiliser of the origin. In addition to a scaling dimension $\Delta$ and a representation $\mathcal R$ of the spatial rotation group $SO(D-2)$, a general Carrollian primary can transform nontrivially under the intrinsic Carroll boosts. Denoting its components by $\mathcal O_A$, the primary conditions at the origin can be expressed schematically as \cite{Bagchi:2016bcd, Nguyen:2023vfz}
\begin{equation}
 \begin{aligned}
 [\mathcal D,\mathcal O_A]&=\Delta\mathcal O_A,&
 [J_{ab},\mathcal O_A]&=(\Sigma_{ab})_A{}^B\mathcal O_B,\\
 [B_a,\mathcal O_A]&=(b_a)_A{}^B\mathcal O_B,&
 [K_a,\mathcal O_A]&=[K_u,\mathcal O_A]=0.
 \end{aligned}
 \label{eq:intro_primary_labels}
\end{equation}
Here the matrices $b_a$ commute with one another and transform as a vector under spatial rotations. The conventional massless scattering dictionary employs primaries with trivial intrinsic boost action, $b_a=0$, labelled only by $(\Delta,\Sigma)$. For instance, in a three-dimensional Carrollian CFT, primaries
with trivial intrinsic boost action are labelled by $(h,\bar h)$,
where $\Delta=h+\bar h$ and $J=h-\bar h$ denote the scaling
dimension and spatial spin, respectively. Through the modified
Mellin transformation, the latter is related to the helicity
of the corresponding massless bulk particle. Global conformal
Carroll covariance, however, imposes no analogous restriction
on the scaling dimension $\Delta$. A particular value, such as the radiative weight $(D-2)/2$ of a free scalar extrapolated to null infinity, can nevertheless be selected by the bulk asymptotic falloff and the definition of the boundary field.

The limitation of these representations is visible directly at the level of the Casimirs. In the conventions of \eqref{eq:intro_generator_map}, the quadratic bulk \textit{mass-squared} Casimir is proportional to
\begin{equation}
 \mathsf P^2=\mathsf P_a\mathsf P_a-2\mathsf P_+\mathsf P_-
 =B_aB_a-HK_u,
\end{equation}
Since $K_u$ annihilates a primary at the origin and commutes with $H$, the Casimir acts there through the intrinsic boost matrices $b_a b_a$. Consequently, the primaries with trivial boost action have vanishing quadratic  Casimir and describe only the massless sector of bulk Poincar\'e representations, regardless of the choice of $\Delta$ and $J$. Incorporating massive particles requires a nonzero boost Casimir, and hence a genuinely nontrivial representation of the Carroll boosts. In higher dimensions these boosts transform as a vector under the rotation group and their representation must be specified jointly with the action of the generator. 

In this work, we restrict our attention to three-dimensional
Minkowski spacetime, where the representation-theoretic problem
simplifies considerably. Representations of the two-dimensional
conformal Carroll algebra \cite{Bagchi:2009pe} have been extensively
studied in the context of three-dimensional flat-space holography,
with applications to gravitational thermodynamics
\cite{Bagchi:2010eg,Bagchi:2012cy,Bagchi:2012xr,Barnich:2012xq,Poulias:2025eck,Aggarwal:2025hji},
one-loop partition functions \cite{Barnich:2015mui}, boundary
stress tensors \cite{Hartong:2015usd,Detournay:2014fva,Bagchi:2015wna}, bulk reconstruction \cite{Chen:2023naw,Hao:2025btl} and
holographic entanglement entropy 
\cite{Bagchi:2014iea,Jiang:2017ecm,Apolo:2020bld,Grumiller:2023rzn,Caminiti:2026pma,Myers:2026adn}.

With only one spatial direction on the boundary, a Carrollian
primary is characterised by two quantum numbers $(\Delta,\xi)$,
its scaling dimension and intrinsic Carroll boost charge.
The global conformal Carroll group is isomorphic to the
three-dimensional Poincar\'e group, and its two Casimir invariants
take the values
\begin{equation}
 \mathcal C_1=\xi^2,\qquad
 \mathcal C_2=2\xi(\Delta-1),
\end{equation}
corresponding respectively to the bulk mass squared and twice
the Pauli--Lubanski scalar. Representations with non-vanishing
boost charge is indispensable for encoding both
the mass and helicity of bulk particles. A first step in this direction was taken in \cite{Dutta:2026etj},
where the scalar bulk-to-boundary propagator and the Carrollian
amplitude dictionary were generalised to massive particles in
three dimensions. In the present work, we develop a
representation-theoretic formulation of this correspondence
and extend it to massive spinning particles, establishing how
the Carrollian quantum numbers are determined by the mass and
helicity of the corresponding bulk Poincar\'e representations. 

The paper is organised as follows. In Section~2, we review
two-dimensional Carrollian CFTs and determine the three-point
functions of primary operators with arbitrary scaling dimensions
and boost charges at separated angular positions. In Section~3,
we construct Carrollian primary operators associated with massive
bulk particles and establish the relation between their respective
representation labels. In Section~4, we briefly review
Maxwell--Chern--Simons theory and topologically massive gravity
before applying the resulting dictionary to explicit three-
and four-point scattering amplitudes. Finally, Section~5
summarises our results and discusses open questions.


\section{Two-dimensional Carrollian CFT}
\label{sec:2}

In this section we review some basic elements of two-dimensional Carrollian CFTs and determine the three-point function of primary operators using symmetry arguments. As null infinity has the topology of $\mathscr C=\mathbb R_u\times S^1_\phi$, we shall formulate these correlation functions on a cylinder.  The conformal Carroll group in two dimensions is isomorphic to the asymptotic symmetry group of 3d asymptotically flat spacetimes, i.e. the BMS$_3$ group, consisting of superrotations
$L_n$ and supertranslations $M_n$ ($n\in\mathbb Z$):
\begin{subequations}\label{eq:fullBMS}
	\begin{align}
		[L_n,L_m]&=(n-m)L_{n+m}
		+\frac{c_L}{12}n(n^2-1)\delta_{n+m,0},\\
		[L_n,M_m]&=(n-m)M_{n+m}
		+\frac{c_M}{12}n(n^2-1)\delta_{n+m,0},\\
		[M_n,M_m]&=0.
	\end{align}
\end{subequations}
The global subgroup, spanned by the generators
$\{L_{0,\pm1},M_{0,\pm1}\}$ is
isomorphic to $\mathfrak{iso}(2,1)$. The asymptotic symmetry generators act as local conformal transformations on the intrinsic Carroll geometry of null infinity. The supertranslations ($M_n$) induce an angle-dependent translations in $u$ and the superrotations ($L_n$) reparametrizations of the circle. In the chosen cylinder convention their coordinate vector fields are
\begin{equation}
	\ell_n=\mathrm{i} e^{\mathrm{i} n\phi}(\partial_\phi+\mathrm{i} n u\partial_u),
	\qquad m_n=\mathrm{i} e^{\mathrm{i} n\phi}\partial_u.
	\label{eq:geometric}
\end{equation}
A primary operator $\mathcal O_{\Delta,\xi}$ in a two-dimensional
Carrollian CFT is characterised by its scaling dimension $\Delta$
and intrinsic Carroll boost charge $\xi$, defined through its
transformation under the dilatation and Carroll boost generators
at the origin of the plane. At an arbitrary point on the cylinder,
the corresponding transformation laws are
\begin{subequations}\label{eq:reviewPrimary}
	\begin{align}
		[L_n,\mathcal{O}_{\Delta,\xi}]&=\mathrm{i} e^{\mathrm{i} n\phi}
		(\partial_\phi+\mathrm{i} n u\partial_u+\mathrm{i} n\Delta-n^2\xi u)\mathcal{O}_{\Delta,\xi},\\
		[M_n,\mathcal{O}_{\Delta,\xi}]&=\mathrm{i} e^{\mathrm{i} n\phi}
		(\partial_u+\mathrm{i} n\xi)\mathcal{O}_{\Delta,\xi}.
	\end{align}
\end{subequations}
We assume that the vacuum is invariant under the six global generators. Subsequently the Ward identities of associated generators are sufficient to fix the two and three point correlation functions. Thus by ``primary'' in the subsequent calculation we mean the corresponding global (quasi-primary) transformation law, without assumptions about further descendants or the full operator spectrum.

The two point functions admits two branches of correlation functions. The \emph{magnetic}
branch exists at separated angular positions. For two insertions with
equal weights $\Delta_1=\Delta_2\equiv\Delta$ and equal boost charges
$\xi_1=\xi_2\equiv\xi$, This is given by \cite{Bagchi:2009pe}
\begin{equation} 
	G_{2,\mathrm{mag}}(u_i,\phi_i)=
	\frac{C_{12}}{(2\sin(\phi_{12}/2))^{2\Delta}}
	\exp\!\left[-\xi u_{12}\cot\frac{\phi_{12}}2\right],
	\label{eq:mag2}
\end{equation}
Here we have used the following shorthand  $u_{12}=u_1-u_2$, and $\phi_{12}=\phi_1-\phi_2$. At $\xi=0$ this becomes the familiar, time-independent CFT-like
angular two-point function.

The so called \emph{electric}, or ultralocal, branch is given by 

\begin{align}
	\label{eq:elec2ansatz}
	G_2(u_i,\phi_i)
	= C_{12}\,
	e^{i\xi u_{12}}\,
	u_{12}^{-(\Delta_1+\Delta_2-1)}
	\delta(\phi_{12}),
	\qquad \xi_1+\xi_2=0.
\end{align}

This branch encodes the free propagation amplitude of massive particle in 3D Minkowski space. This branch also admits a three point function, which is expected to be equivalent the three particle scattering amplitudes. A special case of this three point function was discussed in \cite{Dutta:2026etj}. Below we solve the Ward identities in full generality and fix the most general three point function.

\subsection{Three Point function}
\label{sec:Msolve}
\label{sec:setup}
Consider the vacuum three-point function
\begin{equation}
	\mathcal{G}(u_i,\phi_i)=\big\langle\mathcal{O}_{\Delta_1,\xi_1}(u_1,\phi_1)
	\mathcal{O}_{\Delta_2,\xi_2}(u_2,\phi_2)
	\mathcal{O}_{\Delta_3,\xi_3}(u_3,\phi_3)\big\rangle .
	\label{eq:Gdef}
\end{equation}
Global invariance of the vacuum means that the sum of the three
commutators vanishes. Factoring out the common $\mathrm{i}$ in
\eqref{eq:reviewPrimary}, the \emph{three supertranslation}
identities are
\begin{subequations}\label{eq:Mexplicit}
	\begin{align}
		M_0:\quad& (\partial_{u_1}+\partial_{u_2}+\partial_{u_3})\mathcal{G}=0,\label{eq:Mzero}\\
		M_{+1}:\quad&\sum_{i=1}^3 e^{\mathrm{i}\phi_i}
		(\partial_{u_i}+\mathrm{i}\xi_i)\mathcal{G}=0,\label{eq:Mplus}\\
		M_{-1}:\quad&\sum_{i=1}^3 e^{-\mathrm{i}\phi_i}
		(\partial_{u_i}-\mathrm{i}\xi_i)\mathcal{G}=0.\label{eq:Mminus}
	\end{align}
\end{subequations}
The \emph{three superrotation} identities are
\begin{subequations}\label{eq:Lexplicit}
	\begin{align}
		L_0:\quad& \sum_{i=1}^3\partial_{\phi_i}\mathcal{G}=0,\label{eq:Lzero}\\
		L_{+1}:\quad&\sum_{i=1}^3 e^{\mathrm{i}\phi_i}
		(\partial_{\phi_i}+\mathrm{i} u_i\partial_{u_i}
		+\mathrm{i}\Delta_i-\xi_i u_i)\mathcal{G}=0,\label{eq:Lplus}\\
		L_{-1}:\quad&\sum_{i=1}^3 e^{-\mathrm{i}\phi_i}
		(\partial_{\phi_i}-\mathrm{i} u_i\partial_{u_i}
		-\mathrm{i}\Delta_i-\xi_i u_i)\mathcal{G}=0.\label{eq:Lminus}
	\end{align}
\end{subequations}
 Let us also introduce the following notation
\begin{equation}
	z_i=e^{\mathrm{i}\phi_i},\qquad z_{ij}=z_i-z_j,\qquad
	S_{ij}=2\sin\frac{\phi_i-\phi_j}{2},\qquad
	\partial_{\phi_i}=\mathrm{i} z_i\partial_{z_i}.
	\label{eq:coords}
\end{equation}

\subsubsection{Supertranslation constraints}

In the variables \eqref{eq:coords}, the three equations \eqref{eq:Mexplicit} take the compact form $\sum_i z_i^n(\partial_{u_i}+\mathrm{i}n\xi_i)\mathcal G=0$. For fixed distinct $z_i$, this is a linear system for the three time
derivatives. Its coefficient matrix and determinant are
\begin{equation}
	\mathsf A=\begin{pmatrix}
		1&1&1\\ z_1&z_2&z_3\\z_1^{-1}&z_2^{-1}&z_3^{-1}
	\end{pmatrix},\qquad
	\det\mathsf A
	=\frac{z_{12}z_{23}z_{31}}{z_1z_2z_3}\neq0.
	\label{eq:detA}
\end{equation}
Consequently each $\partial_{u_i}\mathcal{G}$ is a fixed multiple of
$\mathcal{G}$. We write
\begin{equation}
	\partial_{u_i}\mathcal{G}=\mathrm{i}\alpha_i(z_1,z_2,z_3)\mathcal{G}.
	\label{eq:uderv}
\end{equation}
Because the $\alpha_i$ depend on angles only, the three equations
integrate to
\begin{equation}
	{\displaystyle
		\mathcal{G}(u_i,z_i)=F(z_1,z_2,z_3)
		\exp\!\left(\mathrm{i}\sum_{i=1}^3\alpha_i(z_j)u_i\right).}
	\label{eq:factor}
\end{equation}
The above equations completely fix the null time dependence of the three point function. Now, substituting \eqref{eq:uderv} into each of the three equations gives,
respectively,
\begin{subequations}\label{eq:alphasys}
	\begin{align}
		M_0:&\quad\alpha_1+\alpha_2+\alpha_3=0,\label{eq:alpha0}\\
		M_{+1}:&\quad z_1\alpha_1+z_2\alpha_2+z_3\alpha_3
		=-(z_1\xi_1+z_2\xi_2+z_3\xi_3),\label{eq:alphap}\\
		M_{-1}:&\quad\frac{\alpha_1}{z_1}+\frac{\alpha_2}{z_2}
		+\frac{\alpha_3}{z_3}
		=\frac{\xi_1}{z_1}+\frac{\xi_2}{z_2}+\frac{\xi_3}{z_3}.
		\label{eq:alpham}
	\end{align}
\end{subequations}
For convenience let us define
\begin{equation}
	A=z_1\xi_1+z_2\xi_2+z_3\xi_3,
	\qquad B=\frac{\xi_1}{z_1}+\frac{\xi_2}{z_2}+\frac{\xi_3}{z_3}.
	\label{eq:AB}
\end{equation}
Eliminating $\alpha_3$ using \eqref{eq:alphasys}, the remaining equations become
\begin{align}
	(z_1-z_3)\alpha_1+(z_2-z_3)\alpha_2&=-A,
	\label{eq:elim1}\\
	\left(\frac1{z_1}-\frac1{z_3}\right)\alpha_1
	+\left(\frac1{z_2}-\frac1{z_3}\right)\alpha_2&=B.
	\label{eq:elim2}
\end{align}
Set $X_1=(z_1-z_3)\alpha_1$ and
$X_2=(z_2-z_3)\alpha_2$. Since
$z_i^{-1}-z_3^{-1}=-(z_i-z_3)/(z_i z_3)$, this reduces to
\begin{equation}
	X_1+X_2=-A,\qquad
	\frac{X_1}{z_1}+\frac{X_2}{z_2}=-z_3 B.
	\label{eq:twoByTwo}
\end{equation}
Eliminating $X_2$ yields
\begin{equation}
	X_1\left(\frac1{z_1}-\frac1{z_2}\right)
	=-z_3B+\frac{A}{z_2},
	\qquad
	X_1=\frac{z_1(-A+z_2z_3B)}{z_1-z_2}.
	\label{eq:X1}
\end{equation}
Dividing by $z_1-z_3$ produces $\alpha_1$. The other two follow
by cyclic permutation. The unique answer is
\begin{equation}
		\alpha_i=\frac{z_i(-A+z_jz_k B)}{(z_i-z_j)(z_i-z_k)},
		\qquad\{i,j,k\}=\{1,2,3\}
	\label{eq:alphaFinal}
\end{equation}

\subsubsection{Superrotation constraints}
\label{sec:alphaCheck}
\label{sec:Fsolve}
\label{sec:Ldecomp}
For the ease of notation let us define the angular operators
\begin{equation}
	\mathcal{V}_n\equiv\sum_{i=1}^3z_i^{n+1}\partial_{z_i},
	\qquad n=-1,0,1,
	\label{eq:Vdef}
\end{equation}
i.e., $\mathcal{V}_{-1}=\sum_i\partial_{z_i}$,
$\mathcal{V}_0=\sum_i z_i\partial_{z_i}$ and
$\mathcal{V}_1=\sum_i z_i^2\partial_{z_i}$.

The infinitesimal variation of the three point function with respects to these superrotation generators would be
common prefactor $\mathrm{i}$:
\begin{equation}
	\delta_{L_n}\mathcal{G}
	=\sum_{i=1}^3z_i^n
	(\partial_{\phi_i}+\mathrm{i} n u_i\partial_{u_i}
	+\mathrm{i} n\Delta_i-n^2\xi_i u_i)\mathcal{G}.
	\label{eq:Wdef}
\end{equation}
From \eqref{eq:factor}, using
$\partial_{u_i}\mathcal{G}=\mathrm{i}\alpha_i\mathcal{G}$ and
$\partial_{\phi_i}\alpha_j=\mathrm{i} z_i\partial_{z_i}\alpha_j$,
we obtain
\begin{align}
	\frac{\delta_{L_n}\mathcal{G}}{\mathcal{G}}
	=&\;\mathrm{i}\left(\mathcal{V}_n\log F+n\sum_{i=1}^3z_i^n\Delta_i\right)
	\notag\\
	&-\sum_{j=1}^3u_j\left(
	\mathcal{V}_n\alpha_j+n z_j^n\alpha_j+n^2 z_j^n\xi_j
	\right).
	\label{eq:Lsplit}
\end{align}
The $u_j$ are independent, so \eqref{eq:Lsplit} is zero precisely
when its time-independent part and each of its three time coefficients
vanish. Thus $L_n$ gives two kinds of equations:
\begin{align}
	&{\displaystyle
		\mathcal{V}_n F+n\left(\sum_i\Delta_i z_i^n\right)F=0,
		\quad n=-1,0,1,}\label{eq:FWard}\\
	&{\displaystyle
		\mathcal{V}_n\alpha_j+n z_j^n\alpha_j+n^2 z_j^n\xi_j=0,
		\quad n=-1,0,1,\quad j=1,2,3.}\label{eq:alphaWard}
\end{align}
Thus the three $L_n$ Ward identities contain \emph{nine}
coefficients-of-time conditions plus three equations for $F$.
We now solve both sets.

The conditions \eqref{eq:alphaWard} follow from the three supertranslation constraints; no additional restriction on the $\xi_i$
is required. Here is an algebraic proof that checks all three values of
$n$ and all three insertion labels $j$ simultaneously. Let us define the three already-vanishing supertranslation combinations
\begin{equation}
	\mathscr{C}_k\equiv\sum_{i=1}^3z_i^k(\alpha_i+k\xi_i)=0,
	\qquad k=-1,0,1.
	\label{eq:Ck}
\end{equation}
For fixed $n$, denote the coefficient of $u_j$ in
\eqref{eq:Lsplit} by
\begin{equation}
	\beta_j^{(n)}
	\equiv\mathcal{V}_n\alpha_j+n z_j^n\alpha_j+n^2 z_j^n\xi_j.
	\label{eq:beta}
\end{equation}
We want to prove that all three $\beta_j^{(n)}$ vanish.
Act with $\mathcal{V}_n$ on \eqref{eq:Ck}. Since
$\mathcal{V}_n z_i^k=k z_i^{k+n}$ and the charges $\xi_i$ are constants,
\begin{equation}
	0=\mathcal{V}_n\mathscr{C}_k
	=\sum_i\left[z_i^k\mathcal{V}_n\alpha_i
	+k z_i^{k+n}(\alpha_i+k\xi_i)\right].
	\label{eq:VnCk}
\end{equation}
Subtracting this identity from the sum of the $\beta_i^{(n)}$ gives
\begin{align}
	\sum_{i=1}^3z_i^k\beta_i^{(n)}
	&= (n-k)\sum_i z_i^{n+k}\alpha_i
	+(n^2-k^2)\sum_i z_i^{n+k}\xi_i\notag\\
	&={(n-k)\mathscr{C}_{n+k}}.
	\label{eq:magic}
\end{align}
For $n,k\in\{-1,0,1\}$ this vanishes in every case. Indeed, when
$n+k\in\{-1,0,1\}$ it vanishes by \eqref{eq:Ck}; the only cases
with $n+k=\pm2$ have $n=k=\pm1$, so the prefactor $n-k$ is zero.
Explicitly, the nine cases are
\begin{equation}
	\begin{array}{c|ccc}
		&k=-1&k=0&k=+1\\ \hline
		n=-1&0&-\mathscr{C}_{-1}&-2\mathscr{C}_0\\
		n=0&\mathscr{C}_{-1}&0&-\mathscr{C}_{+1}\\
		n=+1&2\mathscr{C}_0&\mathscr{C}_{+1}&0
	\end{array}
	\quad=\quad0.
	\label{eq:table}
\end{equation}
For each $n$, we have therefore shown
$\sum_i z_i^k\beta_i^{(n)}=0$ for all $k=-1,0,1$.
The coefficient matrix is the same nonsingular matrix $\mathsf A$
from \eqref{eq:detA}. Hence
\begin{equation}
	{\beta_1^{(n)}=\beta_2^{(n)}=\beta_3^{(n)}=0,
		\qquad n=-1,0,1.}
	\label{eq:beta0}
\end{equation}
Equivalently, the following three identities hold for \emph{each}
$j=1,2,3$:
\begin{subequations}\label{eq:Vnalpha}
	\begin{align}
		n=0:\qquad& \mathcal{V}_0\alpha_j=0,\label{eq:V0a}\\
		n=+1:\qquad& \mathcal{V}_1\alpha_j=-z_j(\alpha_j+\xi_j),\label{eq:V1a}\\
		n=-1:\qquad& \mathcal{V}_{-1}\alpha_j=z_j^{-1}(\alpha_j-\xi_j).
		\label{eq:Vm1a}
	\end{align}
\end{subequations}
This completes the time-dependent parts of $L_0$, $L_{+1}$ and
$L_{-1}$, for arbitrary $\xi_i$.

The remaining equations are the time-independent equations
\eqref{eq:FWard}. Writing them out separately,
\begin{subequations}\label{eq:Fthree}
	\begin{align}
		L_0:&\qquad \mathcal{V}_0 F=0,\label{eq:F0}\\
		L_{+1}:&\qquad\left(\mathcal{V}_1+\Delta_1z_1+\Delta_2z_2+\Delta_3z_3\right)F=0,
		\label{eq:F1}\\
		L_{-1}:&\qquad\left(\mathcal{V}_{-1}
		-\frac{\Delta_1}{z_1}-\frac{\Delta_2}{z_2}-\frac{\Delta_3}{z_3}\right)F=0.
		\label{eq:Fm1}
	\end{align}
\end{subequations}
We now construct the solution directly. Let the three pair exponents
$\gamma_{12}=\gamma_{21}$, $\gamma_{23}=\gamma_{32}$,
$\gamma_{31}=\gamma_{13}$ be as yet unknown and consider
\begin{equation}
	F_0=C_{123}\,
	\frac{z_1^{\Delta_1}z_2^{\Delta_2}z_3^{\Delta_3}}
	{z_{12}^{\gamma_{12}}z_{23}^{\gamma_{23}}
		z_{31}^{\gamma_{31}}}.
	\label{eq:Ftrial}
\end{equation}
Its logarithmic derivatives are
\begin{equation}
	\frac{\partial_{z_i}F_0}{F_0}
	=\frac{\Delta_i}{z_i}-\sum_{j\neq i}\frac{\gamma_{ij}}{z_i-z_j}.
	\label{eq:Flog}
\end{equation}
We test the three equations one by one.

Summing \eqref{eq:Flog} over $i$ gives
\begin{align}
	\mathcal{V}_{-1}\log F_0
	&=\sum_i\frac{\Delta_i}{z_i}
	-\sum_{i<j}\gamma_{ij}
	\left[\frac1{z_i-z_j}+\frac1{z_j-z_i}\right]\notag\\
	&=\sum_i\frac{\Delta_i}{z_i}.
	\label{eq:checkFm}
\end{align}
This is exactly \eqref{eq:Fm1}, for \emph{any} $\gamma_{ij}$.

Multiplying \eqref{eq:Flog} by $z_i$ and summing yields
\begin{align}
	\mathcal{V}_0\log F_0
	&=\sum_i\Delta_i
	-\sum_{i<j}\gamma_{ij}
	\frac{z_i-z_j}{z_i-z_j}\notag\\
	&=\Delta_1+\Delta_2+\Delta_3
	-\gamma_{12}-\gamma_{23}-\gamma_{31}.
	\label{eq:checkF0}
\end{align}
Thus $L_0$ requires
\begin{equation}
	\gamma_{12}+\gamma_{23}+\gamma_{31}
	=\Delta_1+\Delta_2+\Delta_3.
	\label{eq:homogeneity}
\end{equation}

Multiplying \eqref{eq:Flog} by $z_i^2$ and summing,
\begin{align}
	\mathcal{V}_1\log F_0
	&=\sum_i\Delta_i z_i
	-\sum_{i<j}\gamma_{ij}
	\frac{z_i^2-z_j^2}{z_i-z_j}\notag\\
	&=\sum_i\Delta_i z_i
	-\sum_{i<j}\gamma_{ij}(z_i+z_j).
	\label{eq:checkF1}
\end{align}
The $L_{+1}$ equation \eqref{eq:F1} then becomes
\begin{equation}
	(2\Delta_1-\gamma_{12}-\gamma_{31})z_1
	+(2\Delta_2-\gamma_{12}-\gamma_{23})z_2
	+(2\Delta_3-\gamma_{23}-\gamma_{31})z_3=0.
	\label{eq:systemGamma}
\end{equation}
A solution valid for arbitrary distinct angular positions requires
\begin{equation}
	\gamma_{12}+\gamma_{31}=2\Delta_1,\qquad
	\gamma_{12}+\gamma_{23}=2\Delta_2,\qquad
	\gamma_{23}+\gamma_{31}=2\Delta_3.
	\label{eq:gammaeq}
\end{equation}
Adding and subtracting these three equations yields
\begin{equation}
	{\begin{aligned}
			\gamma_{12}&=\Delta_1+\Delta_2-\Delta_3,\\
			\gamma_{23}&=\Delta_2+\Delta_3-\Delta_1,\\
			\gamma_{31}&=\Delta_3+\Delta_1-\Delta_2.
	\end{aligned}}
	\label{eq:gammas}
\end{equation}
They automatically satisfy the $L_0$ condition
\eqref{eq:homogeneity}.

Combining \eqref{eq:factor} and \eqref{eq:alphaFinal} gives the general three-point function:
\begin{equation}
	\boxed{\displaystyle
		\begin{aligned}
			\mathcal{G}(u_i,\phi_i)&=C_{123}\,
			\frac{\exp\!\left(\mathrm{i}\sum_{i=1}^3\alpha_i u_i\right)}
			{S_{12}^{\Delta_1+\Delta_2-\Delta_3}
				S_{23}^{\Delta_2+\Delta_3-\Delta_1}
				S_{31}^{\Delta_3+\Delta_1-\Delta_2}},\\[4pt]
			\alpha_i&=\frac{z_i\left[-\sum_\ell z_\ell\xi_\ell
				+z_jz_k\sum_\ell\xi_\ell/z_\ell\right]}
			{(z_i-z_j)(z_i-z_k)},\quad \{i,j,k\}=\{1,2,3\}.
	\end{aligned}}
	\label{eq:result}
\end{equation}
The three supertranslation identities hold by construction, as expressed in \eqref{eq:alphasys}. For each superrotation, the time-dependent coefficients in \eqref{eq:Lsplit} vanish by \eqref{eq:Vnalpha}, and the time-independent part vanishes by \eqref{eq:FWard} and \eqref{eq:gammas}. Thus all six Ward identities hold identically for arbitrary $(\Delta_i,\xi_i)$, with no additional constraints on these labels.

\section{Massive spinning fields in Carrollian holography}

In this section, we develop a representation-theoretic
formulation of the massive Carrollian dictionary initiated
in \cite{Dutta:2026etj} and extend it to massive spinning particles. Our starting point is a complex parametrisation of the massive momentum shell that allows us to associate an on-shell massive momentum with a null direction. Using this parametrisation, we construct Carrollian primary operators through an integral transformation of the momentum-space creation and annihilation operators associated with massive bulk particles.

We demonstrate that requiring these operators to transform as primaries under the global conformal Carroll group fixes their scaling dimensions and intrinsic boost charges in terms of the mass and helicity of the corresponding bulk particles. These relations are independently recovered by matching the Casimir invariants of the global conformal Carroll and Poincar\'e algebras. The resulting integral transformation provides the basis for the scattering amplitude dictionary developed in the following section.

\subsection{Global Carroll algebra and massive momentum space}

We work in three-dimensional Minkowski spacetime with mostly-plus metric and use cylinder coordinates $(u,\phi)$ at null infinity.  The global part of BMS$_3$ is generated by
\begin{equation}
	\{L_0,L_{\pm1},M_0,M_{\pm1}\}
\end{equation}
and is isomorphic to the three-dimensional Poincar\'e algebra.  The generators are related as follows
\begin{equation}
	L_0=J_{12},\qquad L_{\pm1}=J_{01}\pm \ii J_{02},
	\qquad
	M_0=P_0,\qquad M_{\pm1}=P_1\pm \ii P_2.
	\label{eq:isomorphism}
\end{equation}
Let us also recall the Primary Operators for the purpose of this section. A Carroll Primary of weights $(\Delta,\xi)$ transforms on the cylinder as
\begin{align}
	[L_n,\cO_{\Delta,\xi}]&=
	\ii e^{\ii n\phi}
	\left(
	\p_\phi+\ii n u\p_u+\ii n\Delta-n^2\xi u
	\right)\cO_{\Delta,\xi},
	\label{eq:primaryL}\\
	[M_n,\cO_{\Delta,\xi}]&=
	\ii e^{\ii n\phi}
	\left(
	\p_u+\ii n\xi
	\right)\cO_{\Delta,\xi}.
	\label{eq:primaryM}
\end{align}
All sign assignments below are tied to \eqref{eq:isomorphism}--\eqref{eq:primaryM}.  A simultaneous change in the sign of the Poincar\'e generators or in the plane-wave convention changes some intermediate signs but not the invariant Casimir statements.

Let us parameterize an on-shell massive momentum by
\begin{equation}
	p^\mu(\omega,\phi)
	=(\omega+m)q^\mu(\phi)+\ii m\,\p_\phi q^\mu(\phi),
	\qquad
	q^\mu=(1,\cos\phi,\sin\phi),
	\label{eq:momentumparam}
\end{equation}

It is useful to introduce the lightcone coordinates,
\begin{equation}
	p_0=\omega+m,
	\qquad
	p_+\equiv p_1+\ii p_2=\omega e^{\ii\phi},
	\qquad
	p_-\equiv p_1-\ii p_2=(\omega+2m)e^{-\ii\phi},
	\label{eq:pcomplex}
\end{equation}
Although complex, the above parametrisation satisfies the massive on-shell condition and reduces smoothly to the familiar null momentum parametrisation in the massless limit. Furthermore it is also important to point out that this momenta is orthogonal to a null direction.
\begin{equation}
	p^2=-m^2, \qquad q.p=0
\end{equation}

The geometric motivation for choosing such a  complex parametrisation
\eqref{eq:momentumparam} becomes apparent when considering the
behaviour of massive plane waves near null infinity. A point
approaching future null infinity along the generator labelled by
$\varphi$ can be written as
$X^\mu=r q^\mu(\varphi)+u\,\delta^\mu_0$, with $r\to\infty$
at fixed $(u,\varphi)$. The corresponding plane-wave phase is
determined by
\begin{equation}
 \begin{aligned}
 p(\omega,\phi)\cdot X
 &=r\,p(\omega,\phi)\cdot q(\varphi)-(\omega+m)u,\\
 p(\omega,\phi)\cdot q(\varphi)
 &=-(\omega+m)\bigl[1-\cos(\phi-\varphi)\bigr]
 -\ii m\sin(\phi-\varphi).
 \end{aligned}
 \label{eq:complexradialphase}
\end{equation}
When the two angular labels coincide, $\phi=\varphi$, the
orthogonality condition $p\cdot q=0$ eliminates the radial
dependence of the plane wave, leaving only the retarded-time
dependence $\exp[-\ii(\omega+m)u]$. Since a real timelike
momentum cannot be orthogonal to a nonzero real null vector,
complexification allows us to realise this property while
preserving the massive on-shell condition $p^2=-m^2$.
This observation motivates the shifted-energy Fourier kernel
introduced below.

\subsection{Construction of Carrollian primaries from the bulk}

Let us first consider a scalar field. For our purpose We need to decompose the positive and negative frequency sectors as
\begin{equation}
	\Phi(X)=\Phi^+(X)+\Phi^-(X),
\end{equation}
where
\begin{align}
	\Phi^+(X)\sim \int \frac{d^{3}p}{(2\pi)^3} \;a(\omega,\phi)e^{\ii p\cdot X},\quad
	\Phi^-(X)\sim \int \frac{d^{3}p}{(2\pi)^3}\;a^\dagger(\omega,\phi)e^{-\ii p\cdot X}.
\end{align}
Let us also introduce the following notation, $\sigma=\pm1$ and
\begin{equation}
	a_+(\omega,\phi)=a(\omega,\phi),
	\qquad
	a_-(\omega,\phi)=a^\dagger(\omega,\phi),
\end{equation}
This allows us to define the following operators
\begin{equation}
		\cO^\sigma_{\Delta}(u,\phi)
		=N_\Delta\int_0^\infty d\omega\;
		\omega^{\Delta-1}
		e^{\ii\sigma(\omega+m)u}
		a_\sigma(\omega,\phi).
	\label{eq:Odef}
\end{equation}
The angular coordinate $\phi$ is the same used in the momentum parametrisation and the coordinate u is exchanged for the variable $\omega$ in the parametrisation. The integral transformation in \eqref{eq:Odef} changes the basis from standard momentum eigenbasis, that diagonalizes translations, into  the Carrollian primary basis, adapted to null infinity and diagonalizes the Carroll boost instead.  The requirement that the transformed operator close under all six global generators actually constraints the quantum numbers. In the following we shall show that for generic $\Delta$ the Lorentz generators mix neighboring Mellin weights, and only special values of $\Delta$ define an isolated primary representation. we discuss this truncation in the following which also allows us to identify the value of $\Delta$ in terms of bulk spin.
For later convenience let us also point out the  inverse transformation of \eqref{eq:Odef} for fixed values of the quantum numbers,
\begin{equation}
	a_\sigma(\omega,\phi)
	=\frac{\omega^{1-\Delta}}{2\pi N_\Delta}
	\int_{-\infty}^{\infty}\dd u\;
	e^{-\ii\sigma(\omega+m)u}
	\cO^\sigma_\Delta(u,\phi).
	\label{eq:inverse}
\end{equation}

\paragraph{Tranformation under translations :}

Under the spacetime translations, the two oscillator sectors transform as,
\begin{equation}
	[P_\mu,a_\sigma(p)]=-\sigma p_\mu a_\sigma(p).
	\label{eq:translationosc}
\end{equation}
Using \eqref{eq:pcomplex} and \eqref{eq:Odef}, one obtains
\begin{equation}
	[M_0,\cO^\sigma_\Delta]
	=\ii\p_u\cO^\sigma_\Delta,
	\label{eq:M0sigma}
\end{equation}
while
\begin{align}
	[M_1,\cO^\sigma_\Delta]
	&=\ii e^{\ii\phi}
	\left(\p_u-\ii\sigma m\right)
	\cO^\sigma_\Delta,
	\label{eq:M1sigma}\\
	[M_{-1},\cO^\sigma_\Delta]
	&=\ii e^{-\ii\phi}
	\left(\p_u+\ii\sigma m\right)
	\cO^\sigma_\Delta.
	\label{eq:Mm1sigma}
\end{align}
The origin of the constant terms in \eqref{eq:M1sigma}--\eqref{eq:Mm1sigma} is worth making explicit.  For example, $p_+=\omega e^{\ii\phi}$ implies
\begin{equation}
	\omega e^{\ii\sigma(\omega+m)u}
	=\left(\frac{1}{\ii\sigma}\p_u-m\right)
	e^{\ii\sigma(\omega+m)u}.
\end{equation}
Thus the momentum eigenvalue can be converted into a derivative with respect to $u$ plus a constant $m$.  The latter is precisely what becomes the boost charge on the Carrollian side.

Comparison with \eqref{eq:primaryM} fixes the Carroll boost charge to be
\begin{equation}
	\xi_\sigma=-\sigma m.
	\label{eq:xisigma}
\end{equation}
Therefore the boundary operators $\cO^{\pm}_{\Delta,\xi}(u,\phi)$ carry opposite $\xi$ even though both are associated to the same massive bulk field, which follows directly from the opposite translation eigenvalues of $a$ and $a^\dagger$.

\paragraph{Transformation under Lorentz transformations :}

For a scalar, the Lorentz generators act only through the momentum dependence.  In the variables \eqref{eq:momentumparam}, a convenient representation is
\begin{align}
	[J_0,a_\sigma]&=\ii\p_\phi a_\sigma,
	\label{eq:J0osc}\\
	[J_1,a_\sigma]&=
	e^{\ii\phi}
	\left(\omega\p_\omega+\ii\p_\phi\right)a_\sigma,
	\label{eq:J1osc}\\
	[J_{-1},a_\sigma]&=
	-e^{-\ii\phi}
	\left[(\omega+2m)\p_\omega-\ii\p_\phi\right]a_\sigma.
	\label{eq:Jm1osc}
\end{align}
The $J_0$ transformation immediately gives
\begin{equation}
	[L_0,\cO^\sigma_\Delta]
	=\ii\p_\phi\cO^\sigma_\Delta.
\end{equation}

For $J_1$, integrating the $\omega\p_\omega$ term by parts gives
\begin{equation}
		[L_1,\cO^\sigma_\Delta]
		=\ii e^{\ii\phi}
		\left(
		\p_\phi+\ii u\p_u+\ii\Delta+\sigma m u
		\right)\cO^\sigma_\Delta
	\label{eq:L1sigma}
\end{equation}
Using \eqref{eq:xisigma}, this is precisely
\begin{equation}
	[L_1,\cO^\sigma_\Delta]
	=\ii e^{\ii\phi}
	\left(
	\p_\phi+\ii u\p_u+\ii\Delta-\xi_\sigma u
	\right)\cO^\sigma_\Delta.
\end{equation}

The $J_{-1}$ transformation is more instructive.  The reason is already visible before carrying out the integral.  The derivative acts on $(\omega+2m)\omega^{\Delta-1}$ rather than on $\omega^\Delta$, and
\begin{equation}
	\p_\omega\left[(\omega+2m)\omega^{\Delta-1}\right]
	=\Delta\,\omega^{\Delta-1}
	+2m(\Delta-1)\omega^{\Delta-2}.
	\label{eq:keyIBP}
\end{equation}
The first term has the same Mellin weight as
$\mathcal O^\sigma_\Delta$ and contributes to its primary
transformation law. The second term carries a lower Mellin
weight and therefore constitutes a possible obstruction to
closure. Performing the integration by parts gives
\begin{align}
	[L_{-1},\cO^\sigma_\Delta]
	={}&\ii e^{-\ii\phi}
	\left(
	\p_\phi-\ii u\p_u-\ii\Delta-\xi_\sigma u
	\right)\cO^\sigma_\Delta
	\nonumber\\
	&\quad
	+2m(\Delta-1)e^{-\ii\phi}\,I^\sigma_{\Delta-1},
	\label{eq:Lm1scalar}
\end{align}
where
\begin{equation}
	I^\sigma_{\Delta-1}
	\equiv
	N_\Delta\int_0^\infty\dd\omega\;
	\omega^{\Delta-2}
	e^{\ii\sigma(\omega+m)u}a_\sigma(\omega,\phi).
	\label{eq:Ineighbor}
\end{equation}
 For generic $\Delta$ the transform defines a tower rather than an isolated global Carroll primary.  This is the precise sense in which covariance fixes the Mellin weight.  The $L_1$ equation alone would not see this obstruction; it is the asymmetric $\omega+2m$ structure in $L_{-1}$ that exposes it.  The obstruction disappears at $\Delta=1$.

Thus, for $\Delta=1$, both frequency sectors therefore obey all six primary transformations
\begin{align}
	[M_n,\cO^\sigma_{1}]&=
	\ii e^{\ii n\phi}
	\left(\p_u+\ii n\xi_\sigma\right)\cO^\sigma_1,
	\label{eq:scalarfinalM}\\
	[L_n,\cO^\sigma_{1}]&=
	\ii e^{\ii n\phi}
	\left(
	\p_\phi+\ii n u\p_u+\ii n-n^2\xi_\sigma u
	\right)\cO^\sigma_1,
	\qquad
	\xi_\sigma=-\sigma m.
	\label{eq:scalarfinalL}
\end{align}
The scalar result is therefore not a single primary at fixed $\xi$, but a pair of operators ($\cO^\pm$) with opposite Carroll charge.  Notice that the value $\Delta=1$ is a representation theoretic constraint in this case, which was absent previously in the massless case.

\subsection{Carroll primaries for spinning fields}
\label{sec:spinCarroll}

The scalar construction above fixes the value of $\Delta$ by requiring the frequency transform to close under the global Poincar\'e generators.  The spinning extension is most naturally understood by matching the quantum numbers labeling  the bulk and boundary representations.  
A similar interpretation applies to the familiar mass--dimension
relation in AdS/CFT, which can be understood as the matching of
quadratic Casimir eigenvalues between bulk and boundary
representations. This follows from the fact that the bulk
equation of motion is governed by the quadratic isometry
Casimir, while the extrapolated field transforms in a
representation of the same isometry algebra on the boundary. The corresponding invariants in three-dimensional flat space are the mass and the Pauli--Lubanski scalar.  In our global Carroll conventions it is convenient to use
\begin{align}
 \cC_1&=M_0^2-M_1M_{-1},
 \label{eq:C1}\\
 \cC_2&=2L_0M_0-\frac12\left(
 L_{-1}M_1+L_1M_{-1}+M_1L_{-1}+M_{-1}L_1
 \right).
 \label{eq:C2}
\end{align}
Substitution of the primary differential operators \eqref{eq:primaryL}--\eqref{eq:primaryM} gives, as operator identities on this global primary module,
\begin{equation}
 \cC_1\,\cO_{\Delta,\xi}=\xi^2\cO_{\Delta,\xi},
 \qquad
 \cC_2\,\cO_{\Delta,\xi}=2\xi(\Delta-1)\cO_{\Delta,\xi}.
 \label{eq:C1eig}
\end{equation}

The local primary transformation laws do not require a
highest-weight condition or a state--operator correspondence.
However, the expressions for the quadratic Casimir eigenvalues
follow upon evaluating the Casimirs in a formal
highest-weight representation. These expressions therefore
provide a useful representation-theoretic guide, without
requiring us to assume that the boundary operators belong
to a physical highest-weight module.

Under the identification \eqref{eq:isomorphism}, the bulk
Poincar\'e Casimirs are related to the Carrollian ones by
$P^2=-\mathcal C_1$ and $P\cdot J=\mathcal C_2/2$. For a massive
particle of spin $s$, the bulk eigenvalues
$P^2=-m^2$ and $P\cdot J=ms$ then suggest
\begin{equation}
 \xi^2=m^2,\qquad
 \xi(\Delta-1)=ms.
 \label{eq:CasimirMatching}
\end{equation}
Since the translation analysis has already established
$\xi_\sigma=-\sigma m$, this gives
$\Delta_\sigma=1-\sigma s$. We now derive this relation directly from the covariance
of the bulk mode operators, without invoking highest-weight
conditions. We begin with the explicit helicity frames
of the massive spin-one field.

\subsubsection{Spin one: helicity frames and the oscillator representation}

Consider a massive vector field in three dimensions. For a fixed physical helicity $s$, we distinguish the annihilation (positive-frequency) sector, from $\sigma=-1$, the creation (negative-frequency) sector by the sign of $\sigma$.  These are frequency labels, not helicity labels.  A convenient mode decomposition is
\begin{equation}
 V_\mu^{(s)}(X)\sim\int_0^\infty\dd\omega\,\dd\phi\;\left[
 \varepsilon_\mu^{(s,+)}(p)\,a(\omega,\phi)e^{\ii p\cdot X}
 +\varepsilon_\mu^{(s,-)}(p)\,a^\dagger(\omega,\phi)e^{-\ii p\cdot X}
 \right],
 \label{eq:Vmode}
\end{equation}
where the chosen on-shell polarization satisfies
\begin{equation}
 p^\mu\varepsilon_\mu=0,\qquad
 \ii\eps_{\mu\nu\rho}p^\nu\varepsilon^\rho
 =s m\,\varepsilon_\mu,
 \label{eq:helicityeq}
\end{equation}
It is useful to specify the two \emph{complex} helicity frames rather than leave their choice implicit.  Let $z=e^{\ii\phi}$, and analytically extend the null vector to non-unit complex $z$ by
\begin{equation}
 q^\mu(z)=\left(1,\frac{z+z^{-1}}{2},\frac{z-z^{-1}}{2\ii}\right),
 \qquad
 w=\frac{\omega}{\omega+2m}\,z.
 \label{eq:spinFramesCoord}
\end{equation}
For $m>0$ and $\omega\neq0$ choose
\begin{equation}
 \varepsilon_+^\mu(p)=\frac{\omega}{\sqrt2\,m}\,q^\mu(z),
 \qquad
 \varepsilon_-^\mu(p)=\frac{\omega+2m}{\sqrt2\,m}\,q^\mu(w).
 \label{eq:spinFrames}
\end{equation}
The first frame is adapted directly to the null direction appearing in \eqref{eq:momentumparam}; the second is its dual transverse null direction on the same complex mass shell.  They obey
\begin{equation}
 p\cdot\varepsilon_\pm=0,
 \qquad \varepsilon_\pm^2=0,
 \qquad \varepsilon_+\cdot\varepsilon_-=1.
 \label{eq:spinFramesDual}
\end{equation}
With the orientation chosen so that $\varepsilon_+$ has positive helicity, $\varepsilon_-$ has the opposite helicity as a polarization vector at momentum $p$.  For the two frequency sectors of a \emph{single} physical helicity-$s$ field, however, the negative-frequency coefficient must use the \emph{dual} frame: in the present notation
\begin{equation}
 \varepsilon_\mu^{(s,\sigma)}(p)=\varepsilon_{\sigma s,\mu}(p),
 \qquad s=\pm1,\quad \sigma=\pm1.
 \label{eq:frameSigmaChoice}
\end{equation}

For $s=+1$, the annihilation mode is associated with
$\varepsilon_+$ and the creation mode with
$\varepsilon_-$. For the opposite physical helicity $s=-1$, selected by reversing the sign of the Chern--Simons coupling, these assignments are interchanged. The two polarisation frames are dual on the complex mass shell and correspond to conjugate polarisations. They do not represent two independent propagating helicities within a given MCS theory. Their distinct frequency dependence must be retained when constructing the corresponding
Carrollian primary operators.

The asymmetric normalisation of the helicity frames is an
unconventional choice made to simplify the Lorentz transformation rules of the momentum-space oscillators.
In celestial holography, one typically uses polarisations normalised on the physical real mass shell, with the two
frames related by complex conjugation. Such a choice could equally well be adopted here through appropriate
redefinitions, without changing the underlying representation or the resulting Carrollian primary
transformation laws.

\paragraph{Transformation rules:} The vector transforms under a Lorentz generator through the sum of orbital and intrinsic-spin actions,
\begin{equation}
 [J_{\rho\lambda},V_\mu]
 =(J_{\rho\lambda}^{\mathrm{orb}}V)_\mu
 +(\Sigma_{\rho\lambda})_\mu{}^\nu V_\nu,
 \qquad
 (\Sigma_{\rho\lambda})_\mu{}^\nu
 =\eta_{\rho\mu}\delta_\lambda^\nu-\eta_{\lambda\mu}\delta_\rho^\nu,
 \label{eq:vectorLorentz}
\end{equation}
where common factors of $\ii$ follow the generator convention in \eqref{eq:isomorphism}.  In the complex momentum chart the orbital operators are
\begin{equation}
 \mathscr D_0=\ii\p_\phi,\qquad
 \mathscr D_1=e^{\ii\phi}(\omega\p_\omega+\ii\p_\phi),\qquad
 \mathscr D_{-1}=-e^{-\ii\phi}\bigl[(\omega+2m)\p_\omega-\ii\p_\phi\bigr].
 \label{eq:orbitalSpinOne}
\end{equation}
Writing $\mathsf S_n$ for the matrix action on the vector index, direct differentiation of \eqref{eq:spinFrames} gives
\begin{equation}
 (\mathsf S_0-\mathscr D_0)\varepsilon_\pm
 =(\mathsf S_1-\mathscr D_1)\varepsilon_\pm=0,
 \qquad
 (\mathsf S_{-1}-\mathscr D_{-1})\varepsilon_\pm
 =\pm\frac{2m}{\omega}e^{-\ii\phi}\varepsilon_\pm.
 \label{eq:spinFrameConnection}
\end{equation}
The last relation exhibits the helicity connection in this particular frame: it is not an independent term appended to the oscillator representation.  A momentum-dependent rescaling of the polarization redistributes the connection among generators, while the mass and Pauli--Lubanski eigenvalues are unchanged.

Projecting the Lorentz action onto the selected frame and using $a_+=a$, $a_-=a^\dagger$, we obtain
\begin{align}
 [J_0,a_\sigma]&=\ii\p_\phi a_\sigma,\\
 [J_1,a_\sigma]&=e^{\ii\phi}(\omega\p_\omega+\ii\p_\phi)a_\sigma,\\
 [J_{-1},a_\sigma]&=-e^{-\ii\phi}\bigl[(\omega+2m)\p_\omega-\ii\p_\phi\bigr]a_\sigma
 +\sigma\frac{2ms}{\omega}e^{-\ii\phi}a_\sigma.
 \label{eq:Jm1spin}
\end{align}
Together with $[P_\mu,a_\sigma]=-\sigma p_\mu a_\sigma$, these are the six momentum-space transformations needed in the boundary transform.  Define, as in \eqref{eq:Odef},
\begin{equation}
 \cO^\sigma_\Delta(u,\phi)=N_\Delta\int_0^\infty\dd\omega\;
 \omega^{\Delta-1}e^{\ii\sigma(\omega+m)u}a_\sigma(\omega,\phi).
 \label{eq:spinOneMellin}
\end{equation}
The three translations give $\xi_\sigma=-\sigma m$ and obey the primary form for any $\Delta$.  Integrating by parts in the Lorentz variations gives the primary expressions for $L_0$ and $L_1$, while for $L_{-1}$ one finds
\begin{align}
 [L_{-1},\cO^\sigma_\Delta]
 ={}&\ii e^{-\ii\phi}\bigl(\p_\phi-\ii u\p_u-\ii\Delta-\xi_\sigma u\bigr)
 \cO^\sigma_\Delta
 \nonumber\\
 &+2m(\Delta-1+\sigma s)e^{-\ii\phi}I^\sigma_{\Delta-1}
 +\mathcal B^\sigma_{-1},
 \label{eq:Lm1spin}
\end{align}
where
\begin{equation}
 I^\sigma_{\Delta-1}
 =N_\Delta\int_0^\infty\dd\omega\;
 \omega^{\Delta-2}e^{\ii\sigma(\omega+m)u}a_\sigma,
 \label{eq:spinLowerMellin}
\end{equation}
and $\mathcal B^\sigma_{-1}$ denotes the surface contribution from the integration by parts.  Analogous endpoint terms can arise in the other Lorentz variations.  Apart from these endpoint terms, the lower Mellin moment disappears precisely when
\begin{equation}
 \Delta_\sigma=1-\sigma s.
 \label{eq:spinOneDelta}
\end{equation}
For the spin-one case $s=+1$, the two sectors therefore have
\begin{equation}
\cO^+:\ (\Delta_+,\xi_+)=(0,-m),\qquad
 \cO^-:\ (\Delta_-,\xi_-)=(2,+m).
 \label{eq:spinoneweights}
\end{equation}
With the endpoint prescription understood, their six commutators are explicitly
\begin{align}
 [M_0,\cO^+]&=\ii\p_u\cO^+,&
 [M_0,\cO^-]&=\ii\p_u\cO^-,\nonumber\\
 [M_1,\cO^+]&=\ii e^{\ii\phi}(\p_u-\ii m)\cO^+,&
 [M_1,\cO^-]&=\ii e^{\ii\phi}(\p_u+\ii m)\cO^-,\nonumber\\
 [M_{-1},\cO^+]&=\ii e^{-\ii\phi}(\p_u+\ii m)\cO^+,&
 [M_{-1},\cO^-]&=\ii e^{-\ii\phi}(\p_u-\ii m)\cO^-,
 \label{eq:spinoneplus}
\end{align}
\begin{align}
 [L_0,\cO^+]&=\ii\p_\phi\cO^+,&
 [L_0,\cO^-]&=\ii\p_\phi\cO^-,\nonumber\\
 [L_1,\cO^+]&=\ii e^{\ii\phi}(\p_\phi+\ii u\p_u+mu)\cO^+,&
 [L_1,\cO^-]&=\ii e^{\ii\phi}(\p_\phi+\ii u\p_u+2\ii-mu)\cO^-,\nonumber\\
 [L_{-1},\cO^+]&=\ii e^{-\ii\phi}(\p_\phi-\ii u\p_u+mu)\cO^+,&
 [L_{-1},\cO^-]&=\ii e^{-\ii\phi}(\p_\phi-\ii u\p_u-2\ii-mu)\cO^-.
 \label{eq:spinoneminus}
\end{align}
For $s=-1$ the dimensions are interchanged, $\cO^+:(2,-m)$ and $\cO^-:(0,+m)$. 

\subsubsection{Extension to arbitrary helicity}

For an integer-spin field of definite signed helicity $s=\pm J$, $J\geq1$, the physical polarization tensor can be built locally from a symmetrized product of $J$ spin-one helicity frames,
\begin{equation}
 \varepsilon_{\mu_1\cdots\mu_J}^{(s,\sigma)}(p)
 \propto\varepsilon_{\sigma\,\mathrm{sgn}(s),\mu_1}(p)
 \cdots\varepsilon_{\sigma\,\mathrm{sgn}(s),\mu_J}(p),
 \qquad |s|=J.
 \label{eq:higherSpinFrame}
\end{equation}
The vector-index Lorentz generator acts on each factor.  Hence the connection in \eqref{eq:spinFrameConnection} is additive and contributes $\sigma\,2ms\,e^{-\ii\phi}/\omega$ to the $J_{-1}$ transformation of the corresponding oscillator.  Repeating the Mellin integration gives the same obstruction as in \eqref{eq:Lm1spin}, now with the general signed spin $s$:
\begin{equation}
 [L_{-1},\cO^\sigma_\Delta]
 =\ii e^{-\ii\phi}
 (\p_\phi-\ii u\p_u-\ii\Delta-\xi_\sigma u)\cO^\sigma_\Delta
 +2m(\Delta-1+\sigma s)e^{-\ii\phi}I^\sigma_{\Delta-1}
\end{equation}
Thus, subject to a suitable endpoint prescription, each frequency sector closes on one global Carrollian primary with
\begin{equation}
\Delta_\sigma=1-\sigma s,\qquad \xi_\sigma=-\sigma m,
 \label{eq:Deltaxisigma}
\end{equation}
and its global transformation rules  \footnote{This expression holds up to certain boundary terms, which might introduce non-locality in the dual theory, however they don't interfere with this prescription of expressing the amplitudes as boundary correlator.}
\begin{align}
 [M_n,\cO^\sigma]&=\ii e^{\ii n\phi}
 (\p_u+\ii n\xi_\sigma)\cO^\sigma,
 \label{eq:spinfinalM}\\
 [L_n,\cO^\sigma]&=\ii e^{\ii n\phi}
 (\p_\phi+\ii n u\p_u+\ii n\Delta_\sigma-n^2\xi_\sigma u)\cO^\sigma,
 \qquad n=0,\pm1.
 \label{eq:spinfinalL}
\end{align}
These labels indeed reproduce both bulk invariants,
\begin{equation}
 \xi_\sigma^2=m^2,\qquad \xi_\sigma(\Delta_\sigma-1)=ms,
\end{equation}
and the two frequency sectors form the dual pair
\begin{equation}
 (\Delta_-,\xi_-)=(2-\Delta_+,-\xi_+).
 \label{eq:dualpair}
\end{equation}
For a helicity-$+2$ topologically massive graviton the two weights are $(-1,-m)$ and $(3,+m)$, illustrating the same mechanism beyond spin one.  The tensor-product argument is local to a choice of helicity frame and establishes algebraic covariance of the frequency transforms; a unitary highest-weight realization or a direct extrapolation of the massive bulk propagator would require further analysis.

\section{Amplitudes in topologically massive theories as Carroll correlators}
\label{sec:amplitudes}

The primary operators constructed from the frequency resolved bulk fields allows us to establish a relation between scattering amplitudes involving the massive particles and the Carrollian correlation functions we discussed previously.  For spinning particles the quantity to be transformed is the \emph{helicity amplitude}.  If a tensor amplitude carries open Lorentz indices,
\begin{equation}
	\mathcal M^{\mu_1\cdots\mu_n}(p_1,\ldots,p_n),
\end{equation}
then the physical amplitude for fixed signed spins $s_i$ is obtained by contraction with the corresponding external polarizations,
\begin{equation}
	\mathcal M_{s_1\cdots s_n}
	=\left(\prod_{i=1}^{n}\varepsilon^{(s_i)}_{\mu_i}(p_i)\right)
	\mathcal M^{\mu_1\cdots\mu_n},
	\label{eq:helicityAmplitude}
\end{equation}
with the usual conjugation on outgoing polarizations according to the chosen convention.
Let us also use a frequency sign $\sigma_i=\pm1$ for the annihilation/positive-frequency transform and creation/negative-frequency modes respectively.  The boundary operator on leg $i$ carries the following weights
\begin{equation}
	\Delta_i=1-\sigma_i s_i,
	\qquad
	\xi_i=-\sigma_i m_i.
\end{equation}
The corresponding Carrollian correlator could then be expressed as
\begin{align}
	\mathcal G_{\{\sigma_i,s_i\}}(u_i,\phi_i)
	={}&\left\langle\prod_i
	\cO^{\sigma_i}_{1-\sigma_i s_i,-\sigma_i m_i}(u_i,\phi_i)
	\right\rangle
	\nonumber\\
	={}&\prod_i\left[
	N_i\int_0^\infty\dd\omega_i\,
	\omega_i^{-\sigma_i s_i}
	e^{\ii\sigma_i(\omega_i+m_i)u_i}
	\right]
	\mathcal M_{s_1\cdots s_n}(p_i).
	\label{eq:spinningAmplitudeTransform}
\end{align}
The powers of $\omega_i$ inserted, is no more arbitrary as the massless case. Their values,  $\Delta_i-1$, are exactly fixed by the Poincar\'e representation. Before going into evaluating various massive scattering amplitudes in this basis, let us briefly recall some basic aspects of Topologically massive gauge theories.


\subsection{Boundary Carroll operators in Topologically massive gauge theory}
\label{sec:topologicallyMassiveReview}

Topologically massive theories provide a particularly useful setting
for studying massive spinning particles in three-dimensional Minkowski
spacetime \cite{Deser:1981wh,Deser:1982vy}. In three dimensions, gauge fields and gravity admit
parity-odd Chern-Simons terms, which generate a mass for propagating
degrees of freedom while preserving the underlying gauge or
diffeomorphism invariance. Unlike conventional parity-invariant
massive theories, which propagate both helicities, the 
topologically massive theories possess a single local massive degree
of freedom with a definite helicity, whose sign is determined by
the Chern-Simons coupling. The simplest example is
Maxwell-Chern-Simons (MCS) theory, in which the Maxwell action is
supplemented by an Abelian Chern-Simons term, giving rise to a
massive spin-one excitation. Its gravitational counterpart is
topologically massive gravity (TMG), obtained by supplementing
the Einstein--Hilbert action with a gravitational Chern-Simons
term, which propagates a single massive spin-two mode.
These theories offer a natural arena for illustrating
the massive spinning representations constructed in the previous
section, since their physical excitations carry definite mass
and helicity, precisely the quantum numbers associated with the
Casimir invariants of the three-dimensional Poincar\'e algebra.
 We briefly review their linearised field
equations, physical polarisation states and propagators, before
identifying the corresponding Carrollian primary operators.

\paragraph{Maxwell-Chern-Simons theory:}

The simplest example of a topologically massive gauge theory is the
Maxwell-Chern-Simons (MCS) theory, obtained by supplementing
the Maxwell action with an Abelian Chern-Simons term.  The action is
\begin{equation}
 S_{\mathrm{MCS}}
 =\int\!\dd^3X\left[
 -\frac14F_{\mu\nu}F^{\mu\nu}
 +\frac{s_A m}{2}\epsilon^{\mu\nu\rho}
 A_\mu\partial_\nu A_\rho
 \right],
 \qquad
 F_{\mu\nu}=2\partial_{[\mu}A_{\nu]},
 \qquad m>0,
 \label{eq:TMreviewMCSaction}
\end{equation}
where $s_A=\pm1$ determines the helicity of the propagating
excitation. Varying the action gives the field equation
\begin{equation}
 \partial_\nu F^{\nu\mu}
 +s_A m\epsilon^{\mu\nu\rho}\partial_\nu A_\rho=0.
\end{equation}
The physical content of this equation can be expressed in a
manifestly gauge-invariant manner by introducing the dual
field strength
\begin{equation}
 B^\mu=\frac12\epsilon^{\mu\nu\rho}F_{\nu\rho}.
\end{equation}
The field equation then takes the first-order form
\begin{equation}
 \epsilon^{\mu\nu\rho}\partial_\nu B_\rho
 +s_A m B^\mu=0,
 \qquad
 \partial_\mu B^\mu=0.
\end{equation}
Acting once more with the first-order differential operator
shows that the dual field strength satisfies
\begin{equation}
 (\Box-m^2)B^\mu=0.
\end{equation}
Thus the physical excitation is a massive spin-one particle
whose mass is fixed by the Chern--Simons coupling. The
first-order equation further selects a definite helicity,
leaving a single local propagating degree of freedom.

It is useful to make this helicity projection explicit at
the level of the propagator. Introduce the transverse
projector $\Theta_{\mu\nu}$ and the parity-odd operator
$\mathsf E_{\mu\nu}$,
\begin{equation}
 \Theta_{\mu\nu}
 =\eta_{\mu\nu}-\frac{p_\mu p_\nu}{p^2},
 \qquad
 \mathsf E_{\mu\nu}(p)
 =i\epsilon_{\mu\nu\rho}p^\rho,
 \qquad
 \mathsf E^2=-p^2\Theta.
 \label{eq:TMreviewProjectors}
\end{equation}
The transverse projector removes the longitudinal component
of the gauge field, while $\mathsf E$ distinguishes the two
possible helicities. In Landau gauge, the momentum-space
propagator can be written as
\begin{equation}
 D^{\mathrm{MCS}}_{\mu\nu}(p)
 =-\frac{i}{p^2+m^2-i0}
 \left(
 \Theta_{\mu\nu}
 -\frac{s_A m}{p^2}\mathsf E_{\mu\nu}
 \right),
 \label{eq:TMreviewMCSprop}
\end{equation}
up to the overall sign convention associated with the Fourier
transformation and the definition of the propagator. Besides
the physical massive pole at $p^2=-m^2$, this expression
contains an apparent pole at $p^2=0$. The latter is associated
with the gauge-potential description and does not represent
an additional propagating massless particle.

On the massive momentum shell, the transverse numerator
becomes a projector onto a single helicity. More explicitly,
we may define
\begin{equation}
 \Pi^{(s_A)}_{\mu\nu}(p)
 =\frac12\left(
 \Theta_{\mu\nu}
 +\frac{s_A}{m}\mathsf E_{\mu\nu}
 \right),
 \qquad
 \bigl(\Pi^{(s_A)}\bigr)^2=\Pi^{(s_A)},
 \label{eq:TMreviewMCShelicity}
\end{equation}
where the projector identity holds at $p^2=-m^2$.
The residue of the massive pole is proportional to
$\Pi^{(s_A)}$, confirming that MCS theory describes
a single massive spin-one representation.

\paragraph{Topologically massive gravity :}

A closely related mechanism operates in topologically
massive gravity (TMG), where the Einstein--Hilbert action
is supplemented by a gravitational Chern-Simons term.
Although pure Einstein gravity in three dimensions has
no local propagating degrees of freedom, the higher-derivative
Chern-Simons contribution introduces a massive spin-two
excitation.
The action is
\begin{align}
 S_{\mathrm{TMG}}
 ={-}&\frac{1}{16\pi G}
 \int\!\dd^3X\,\sqrt{-g}\,R
 \nonumber\\
 &+\frac{1}{32\pi G\mu}
 \int\!\dd^3X\,
 \epsilon^{\lambda\mu\nu}
 \left(
 \Gamma^\rho_{\lambda\sigma}
 \partial_\mu\Gamma^\sigma_{\nu\rho}
 +\frac23
 \Gamma^\rho_{\lambda\sigma}
 \Gamma^\sigma_{\mu\tau}
 \Gamma^\tau_{\nu\rho}
 \right),
 \qquad \mu>0.
 \label{eq:TMreviewTMGaction}
\end{align}

The resulting equations of motion are third order in
derivatives and can be expressed in terms of the Einstein
and Cotton tensors,
\begin{equation}
 -G_{\mu\nu}
 +\frac1{\mu}C_{\mu\nu}=0,
 \qquad
 C_{\mu\nu}
 =\epsilon_\mu{}^{\alpha\beta}
 \nabla_\alpha
 \left(
 R_{\beta\nu}-\frac14g_{\beta\nu}R
 \right).
 \label{eq:TMreviewTMGeom}
\end{equation}
The Cotton tensor is symmetric, traceless and covariantly
conserved. Its appearance is responsible for the parity
violation and the propagation of a single helicity. To identify the physical spectrum, we linearise around
three-dimensional Minkowski spacetime,
\begin{equation}
 g_{\mu\nu}=\eta_{\mu\nu}+\kappa h_{\mu\nu},
\end{equation}
and restrict attention to the transverse-traceless sector,
\begin{equation}
 p^\mu h_{\mu\nu}=0,
 \qquad
 \eta^{\mu\nu}h_{\mu\nu}=0.
\end{equation}
The linearised equations admit one propagating massive
spin-two mode with $ p^2=-\mu^2.$
The remaining massless contributions are non-propagating
or gauge degrees of freedom. As in MCS theory, the
parity-odd interaction selects a single massive helicity.

The structure of the propagator is most transparent when
expressed using operators acting on symmetric tensors.
The transverse-traceless spin-two projector is
\begin{equation}
 \mathsf P^{(2)}_{\mu\nu,\rho\sigma}
 =\frac12\left(
 \Theta_{\mu\rho}\Theta_{\nu\sigma}
 +\Theta_{\mu\sigma}\Theta_{\nu\rho}
 -\Theta_{\mu\nu}\Theta_{\rho\sigma}
 \right).
\end{equation}
The parity-odd operator in this sector is obtained by
acting with $\mathsf E$ on each tensor index,
\begin{equation}
 (\mathsf S h)_{\mu\nu}
 =\frac12\left(
 \mathsf E_\mu{}^\rho h_{\rho\nu}
 +\mathsf E_\nu{}^\rho h_{\rho\mu}
 \right),
 \qquad
 \mathsf S^2=-p^2\mathsf P^{(2)}.
 \label{eq:TMreviewSpinTwoOperator}
\end{equation}
In terms of these operators, the gauge-fixed propagator
restricted to the TT sector has the structure
\begin{equation}
 D^{\mathrm{TMG,TT}}(p)
 \ \propto\
 -\frac{i}{p^2}
 \frac{
 \mathsf P^{(2)}
 -\mathsf S/\mu
 }{
 1+p^2/\mu^2-i0
 },
 \label{eq:TMreviewTMGprop}
\end{equation}
where the proportionality suppresses the normalisation
of the gravitational perturbation and terms that do not
contribute to the massive residue.

The pole at $p^2=-\mu^2$ corresponds to the physical
massive graviton. Its residue projects onto a single
helicity $s_h=\pm2$, with the sign determined by the
relative signs of the Einstein--Hilbert and gravitational
Chern--Simons terms. The corresponding polarisation tensor
can be constructed from a massive spin-one polarisation
vector of the appropriate helicity,
\begin{equation}
 \varepsilon_{\mu\nu}^{(s_h)}
 \propto
 \varepsilon_\mu^{(s_h/2)}
 \varepsilon_\nu^{(s_h/2)}.
\end{equation}
Consequently, the physical massive graviton furnishes
an irreducible massive Poincar\'e representation with
definite spin two.

\paragraph{Carrollian operators:}

The propagating modes of MCS theory and TMG furnish massive
Poincar\'e representations characterised by
\begin{equation}
 \mathrm{MCS}:\quad (M,s)=(m,s_A),
 \qquad
 \mathrm{TMG}:\quad (M,s)=(\mu,s_h).
\end{equation}
The corresponding Carrollian primary operators follow directly
from the construction in the preceding section. For either
theory, the positive- and negative-frequency sectors are
described by
\begin{equation}
 \mathcal O^{\sigma}_{1-\sigma s,-\sigma M}(u,\phi)
 =N_\sigma\int_0^\infty\!\dd\omega\,
 \omega^{-\sigma s}
 e^{i\sigma(\omega+M)u}
 a_\sigma(\omega,\phi),
 \qquad \sigma=\pm1,
 \label{eq:TMreviewCarrollOperators}
\end{equation}
where $a_+=a$ and $a_-=a^\dagger$.

For the positive-helicity MCS excitation, $s_A=+1$, this gives
\begin{equation}
 \begin{aligned}
 \mathcal O^+_{0,-m}(u,\phi)
 &=N_+\int_0^\infty\!\frac{\dd\omega}{\omega}\,
 e^{i(\omega+m)u}a(\omega,\phi),\\
 \mathcal O^-_{2,+m}(u,\phi)
 &=N_-\int_0^\infty\!\dd\omega\,\omega\,
 e^{-i(\omega+m)u}a^\dagger(\omega,\phi).
 \end{aligned}
\end{equation}
Similarly, for the positive-helicity graviton in TMG,
$s_h=+2$, we obtain
\begin{equation}
 \begin{aligned}
 \mathcal O^+_{-1,-\mu}(u,\phi)
 &=N_+\int_0^\infty\!\frac{\dd\omega}{\omega^2}\,
 e^{i(\omega+\mu)u}b(\omega,\phi),\\
 \mathcal O^-_{3,+\mu}(u,\phi)
 &=N_-\int_0^\infty\!\dd\omega\,\omega^2\,
 e^{-i(\omega+\mu)u}b^\dagger(\omega,\phi).
 \end{aligned}
 \label{eq:TMreviewExplicitOperators}
\end{equation}
For negative helicity, the scaling dimensions of the two
frequency sectors are interchanged, while their boost charges
remain unchanged. In both theories, the two Carrollian operators however
correspond to the annihilation and creation sectors of the same
massive particle.

\subsection{Three point amplitudes}
We now illustrate on the formula for scattering amplitudes as Carroll correlators through various explicit examples in Topologically massive gauge theories and gravity with matter couplings.

\subsubsection{Three massive scalars}
\label{sssec:massivePhi3}
For completeness, let us first consider a simple case of cubic interaction involving three massive scalar fields.
\begin{align}
	\mathcal L=-\frac12(\partial\Phi)^2-\frac12m^2\Phi^2
	-\frac{\lambda}{3!}\Phi^3.
\end{align}

The stripped tree-level three-point amplitude is a momentum-independent
constant, $\mathcal M_3=\lambda$, up to the overall sign and factor of $i$
chosen in defining scattering amplitudes.  We consider the crossing
$p_1+p_2=p_3$ with $p_i^2=-m^2$.  The associated frequency assignments
are $(\sigma_1,\sigma_2,\sigma_3)=(-,-,+)$, giving rise to the following operators
\begin{equation}
	\quad
		\mathcal O^-_{1,+m}(u_1,\varphi_1),\qquad
		\mathcal O^-_{1,+m}(u_2,\varphi_2),\qquad
		\mathcal O^+_{1,-m}(u_3,\varphi_3).
		\quad
\end{equation}
Every scalar has $\Delta_i=1$, so the three frequency transforms have
unit weight.  With
\begin{equation}
	q^\mu(\varphi)=(1,\cos\varphi,\sin\varphi),\qquad
	p_i^\mu=(\omega_i+m)q_i^\mu+im\partial_{\varphi_i}q_i^\mu,
	\qquad z_i=e^{i\varphi_i},
\end{equation}
the transform reads
\begin{align}
	\mathcal G^{(\Phi^3)}_{--+}
	={}&\mathcal N_{\Phi^3}\lambda
	\int_0^\infty d\omega_1\,d\omega_2\,d\omega_3\,
	e^{-i(\omega_1+m)u_1-i(\omega_2+m)u_2
		+i(\omega_3+m)u_3}
	\nonumber\\[-2pt]
	&\hspace{4em}\times(2\pi)^3\delta^{(3)}(p_1+p_2-p_3).
	\label{eq:massivePhi3Transform}
\end{align}

In the complex Carroll momentum coordinates, the three conservation
equations become
\begin{equation}
	\begin{aligned}
		C_0&=\omega_1+\omega_2-\omega_3+m,\\
		C_+&=\omega_1z_1+\omega_2z_2-\omega_3z_3,\\
		C_-&=\frac{\omega_1+2m}{z_1}
		+\frac{\omega_2+2m}{z_2}
		-\frac{\omega_3+2m}{z_3}.
	\end{aligned}
	\label{eq:massivePhi3Constraints}
\end{equation}
For pairwise-distinct $z_i$, the unique algebraic solution is

\begin{subequations}\label{eq:massivePhi3Roots}
\begin{align}
\omega_1^*
&=m\frac{2z_2(z_1-z_3)+z_1(z_2-z_3)}
{(z_1-z_2)(z_1-z_3)},\\[2pt]
\omega_2^*
&=-m\frac{2z_1(z_2-z_3)+z_2(z_1-z_3)}
{(z_1-z_2)(z_2-z_3)},\\[2pt]
\omega_3^*
&=m\frac{z_3(z_1+z_2)-2z_1z_2}
{(z_1-z_3)(z_2-z_3)}.
\end{align}
\end{subequations}

Where the Jacobian is given by
\begin{equation}
	J=\det\frac{\partial(C_0,C_+,C_-)}
	{\partial(\omega_1,\omega_2,\omega_3)}
	=\frac{(z_1-z_2)(z_1-z_3)(z_2-z_3)}{z_1z_2z_3}.
	\label{eq:massivePhi3Jacobian}
\end{equation}
Defining $S_{ij}=2\sin[(\varphi_i-\varphi_j)/2]$, we have
$J=-iS_{12}S_{13}S_{23}$, so its inverse has the three-scalar angular
structure $1/(S_{12}S_{23}S_{31})$, up to a constant phase.

Introduce the signed on-shell energy variables and Carroll charges
\begin{equation}
	\alpha_i=\sigma_i(\omega_i+m),\qquad
	(\xi_1,\xi_2,\xi_3)=(+m,+m,-m).
\end{equation}
The conservation equations are equivalently
\begin{equation}
	\sum_i\alpha_i=0,\qquad
	\sum_i z_i(\alpha_i+\xi_i)=0,\qquad
	\sum_i z_i^{-1}(\alpha_i-\xi_i)=0.
\end{equation}
Consequently the solutions in \eqref{eq:massivePhi3Roots} obey
\begin{equation}
      \quad
		\alpha_i^*=
		\frac{z_i\bigl(-A+z_jz_kB\bigr)}
		{(z_i-z_j)(z_i-z_k)},\qquad
		A=m(z_1+z_2-z_3),\qquad
		B=m\!\left(\frac1{z_1}+\frac1{z_2}-\frac1{z_3}\right),
		\quad
	\label{eq:massivePhi3Alpha}
\end{equation}
where $\{i,j,k\}=\{1,2,3\}$.  In particular,
$\alpha_1^*=-(\omega_1^*+m)$,
$\alpha_2^*=-(\omega_2^*+m)$,
and $\alpha_3^*=\omega_3^*+m$.
If the complexified momentum integral 
localizes on this solution and yields
\begin{equation}
     \displaystyle
		\mathcal G^{(\Phi^3)}_{--+}
		=\frac{C_{\Phi^3}}{S_{12}S_{23}S_{31}}
		\exp\!\left[-i(\omega_1^*+m)u_1
		-i(\omega_2^*+m)u_2
		+i(\omega_3^*+m)u_3\right].
	\label{eq:massivePhi3Carroll}
\end{equation}
This is exactly the generic-angle global Carrollian three-point form
for $\Delta_1=\Delta_2=\Delta_3=1$ and
$(\xi_1,\xi_2,\xi_3)=(m,m,-m)$, with the time dependence fixed by
$M_{0,\pm1}$ and the angular powers fixed by $L_{0,\pm1}$.
The coupling $\lambda$ enters only through the overall coefficient.

\subsubsection{Two massive charged scalars and a massive spin-one particle}
\label{sssec:MCSmassivemassive}

We consider a massive complex scalar field minimally coupled to
the Maxwell--Chern--Simons gauge field. The scalar Lagrangian is
\begin{equation}
 \mathcal L_\Phi
 =-(D_\mu\Phi)^*D^\mu\Phi-M^2|\Phi|^2,
 \qquad
 D_\mu\Phi=(\partial_\mu-ieA_\mu)\Phi.
\end{equation}
Expanding the covariant derivatives gives the cubic interaction
\begin{equation}
 \mathcal L_{\Phi\Phi A}
 =ieA_\mu\left(
 \Phi\partial^\mu\Phi^*
 -\Phi^*\partial^\mu\Phi
 \right).
 \label{eq:MCS3massiveLint}
\end{equation}
We study the process
$\Phi(p_1)+\Phi^*(p_2)\to B(p_3)$, with
\begin{equation}
 p_1^2=p_2^2=-M^2,\qquad
 p_3^2=-m^2,\qquad
 p_1+p_2=p_3.
\end{equation}
The corresponding reduced cubic amplitude is
\begin{equation}
 \widehat{\mathcal A}_3
 =e\widehat\varepsilon_3\cdot(p_1-p_2)
 =\frac{e\omega_3}{m}q_3\cdot(p_1-p_2).
 \label{eq:MCS3massiveAmplitude}
\end{equation}
Current conservation follows from
$p_3\cdot(p_1-p_2)=p_1^2-p_2^2=0$.
The physical decay channel requires $m>2M$ away from
threshold, although the complexified on-shell calculation
below applies algebraically outside this real kinematic region. 
For the frequency assignment $\boldsymbol{\sigma}=(-,-,+)$,
the corresponding Carrollian primary operators are
\begin{equation}
 \mathcal O^-_{1,+M}(u_1,\varphi_1),\qquad
 \mathcal O^-_{1,+M}(u_2,\varphi_2),\qquad
 \mathcal O^+_{0,-m}(u_3,\varphi_3).
 \label{eq:MCS3massiveWeights}
\end{equation}
Unlike the massless-scalar case, all three operators carry
non-vanishing Carroll boost charges. The frequency transform
of the amplitude takes the form
\begin{align}
 \mathcal G^{(M)}_{--+}
 &=\mathcal N_M\int_0^\infty
 d\omega_1\,d\omega_2\,\frac{d\omega_3}{\omega_3}\,
 e^{-i(\omega_1+M)u_1-i(\omega_2+M)u_2
 +i(\omega_3+m)u_3}
 \nonumber\\[2pt]
 &\hspace{2em}\times
 (2\pi)^3\delta^{(3)}(p_1+p_2-p_3)
 \widehat{\mathcal A}_3.
 \label{eq:MCS3massiveTransform}
\end{align}
The factor $1/\omega_3$ in the external-leg transformation
cancels the factor of $\omega_3$ in the helicity numerator.
In the complex momentum coordinates, the three conservation
equations become
\begin{subequations}\label{eq:MCS3massiveConstraints}
\begin{align}
 C_0&=\omega_1+\omega_2-\omega_3+2M-m,\\
 C_+&=\omega_1z_1+\omega_2z_2-\omega_3z_3,\\
 C_-&=\frac{\omega_1+2M}{z_1}
 +\frac{\omega_2+2M}{z_2}
 -\frac{\omega_3+2m}{z_3}.
\end{align}
\end{subequations}
For pairwise-distinct angular coordinates, these equations
have the unique algebraic solution
\begin{subequations}\label{eq:MCS3massiveRoots}
\begin{align}
 \omega_1^*
 &=\frac{2Mz_2(z_1-z_3)+mz_1(z_2-z_3)}
 {(z_1-z_2)(z_1-z_3)},\\[2pt]
 \omega_2^*
 &=-\frac{2Mz_1(z_2-z_3)+mz_2(z_1-z_3)}
 {(z_1-z_2)(z_2-z_3)},\\[2pt]
 \omega_3^*
 &=m\frac{z_3(z_1+z_2)-2z_1z_2}
 {(z_1-z_3)(z_2-z_3)}.
\end{align}
\end{subequations}
The Jacobian is independent of the particle masses and
coincides with the expression obtained in the scalar
three-point example, \eqref{eq:massivePhi3Jacobian}.

At the solution \eqref{eq:MCS3massiveRoots}, the
polarisation numerator evaluates to
\begin{equation}
 \left.q_3\cdot(p_1-p_2)\right|_*
 =(2M+m)
 \frac{(z_1-z_3)(z_2-z_3)}
 {z_3(z_1-z_2)}.
 \label{eq:MCS3massiveVertexRoot}
\end{equation}
Combining this with the Jacobian gives
\begin{equation}
 \frac1{mJ}
 \left.q_3\cdot(p_1-p_2)\right|_*
 =-\frac{2M+m}{mS_{12}^2}.
 \label{eq:MCS3massiveAngular}
\end{equation}
Consequently, the transformed amplitude becomes
\begin{equation}
 \mathcal G^{(M)}_{--+}
 =C_M^{\mathrm{(3pt)}}
 \frac{
 e^{-i(\omega_1^*+M)u_1
   -i(\omega_2^*+M)u_2
   +i(\omega_3^*+m)u_3}
 }{S_{12}^2}.
 \label{eq:MCS3massiveCarroll}
\end{equation}
The overall factor depending on the particle masses have been absorped in the coefficient $C_M^{\mathrm{(3pt)}}$. The prescribed scaling dimensions and Carroll boost charges:
\begin{subequations}\label{eq:MCS3massiveMatchWeights}
\begin{align}
 (\Delta_1,\Delta_2,\Delta_3)=(1,1,0),\quad
 (\xi_1,\xi_2,\xi_3)=(M,M,-m).
\end{align}
\end{subequations}
For these quantum numbers, the generic-angle, non-contact
global Carrollian Ward identities fix the three-point
correlator to be proportional to $S_{12}^{-2}$ multiplied
by the corresponding time-dependent exponential.
The transformed amplitude 
has precisely this structure. The additional factor
$(2M+m)/m$ in \eqref{eq:MCS3massiveAngular}, contributes to the dynamical three-point
coefficient and is not fixed by global Carrollian symmetry.

\subsubsection{One massive neutral scalar and two massive spin-one particles}
\label{sssec:MCSMCSscalar}

To investigate three-point amplitudes involving two massive
spin-one particles, we introduce a neutral real scalar
$\chi$ of mass $M$, coupled to the MCS field through the
gauge-invariant cubic interaction
\begin{equation}
 \mathcal L_{\mathrm{int}}
 =-\frac{g}{4}\chi F_{\mu\nu}F^{\mu\nu}
 =\frac{g}{2}\chi B_\mu B^\mu.
 \label{eq:MCS3BBchiInteraction}
\end{equation}
This interaction provides a complementary example to the
minimal-coupling process considered above, allowing us to
examine Carrollian correlation functions involving two
massive spinning primary operators.

We consider the decay process
$\chi(p_3)\to B(p_1)+B(p_2)$, with the on-shell conditions
\begin{equation}
 p_1^2=p_2^2=-m^2,\qquad
 p_3^2=-M^2,\qquad
 p_1+p_2=p_3.
\end{equation}
For external dual-field-strength polarisations
$\widehat b_i^\mu=m\widehat\varepsilon_i^\mu
=\omega_iq_i^\mu$, up to fixed helicity phases, the
reduced tree-level amplitude is
\begin{equation}
 \widehat{\mathcal A}_3
 =g\widehat b_1\cdot\widehat b_2
 =g\omega_1\omega_2\,q_1\cdot q_2.
 \label{eq:MCS3BBchiAmplitude}
\end{equation}
The physical decay channel requires $M>2m$ away from
threshold. Both MCS particles carry the same physical
helicity, which we take to be $s=+1$.

For the frequency assignment
$\boldsymbol{\sigma}=(+,+,-)$, the corresponding
Carrollian primary operators are
\begin{equation}
 \mathcal O^+_{0,-m}(u_1,\varphi_1),\qquad
 \mathcal O^+_{0,-m}(u_2,\varphi_2),\qquad
 \mathcal O^-_{1,+M}(u_3,\varphi_3).
 \label{eq:MCS3BBchiWeights}
\end{equation}
The two positive-frequency spin-one transforms each
contribute an inverse power of $\omega$. Consequently,
the Carrollian transform of the amplitude is
\begin{align}
 \mathcal G^{(BB\chi)}_{++-}
 &=\mathcal N_{BB\chi}\int_0^\infty
 \frac{d\omega_1}{\omega_1}
 \frac{d\omega_2}{\omega_2}\,d\omega_3\,
 e^{i(\omega_1+m)u_1+i(\omega_2+m)u_2
 -i(\omega_3+M)u_3}
 \nonumber\\[2pt]
 &\hspace{2em}\times
 (2\pi)^3\delta^{(3)}(p_1+p_2-p_3)
 \widehat{\mathcal A}^{(BB\chi)}_3.
 \label{eq:MCS3BBchiTransform}
\end{align}
The factors of $\omega_1\omega_2$ in the amplitude
cancel the inverse-frequency weights in the external
Carrollian transforms.

The momentum-conservation constraints have the same
form as \eqref{eq:MCS3massiveConstraints}, with the masses
of the first two particles replaced by $m$ and that of
the third particle by $M$. Their solution is
\begin{subequations}\label{eq:MCS3BBchiRoots}
\begin{align}
 \omega_1^*
 &=\frac{2mz_2(z_1-z_3)+Mz_1(z_2-z_3)}
 {(z_1-z_2)(z_1-z_3)},\\[2pt]
 \omega_2^*
 &=-\frac{2mz_1(z_2-z_3)+Mz_2(z_1-z_3)}
 {(z_1-z_2)(z_2-z_3)},\\[2pt]
 \omega_3^*
 &=M\frac{z_3(z_1+z_2)-2z_1z_2}
 {(z_1-z_3)(z_2-z_3)}.
\end{align}
\end{subequations}
As in the previous examples, the Jacobian is independent
of the particle masses and is given by
\eqref{eq:massivePhi3Jacobian}.

Using the identity
\begin{equation}
 q_1\cdot q_2
 =-\bigl[1-\cos(\varphi_1-\varphi_2)\bigr]
 =\frac{(z_1-z_2)^2}{2z_1z_2},
\end{equation}
the angular factor obtained after localisation becomes
\begin{equation}
 \frac{q_1\cdot q_2}{J}
 =\frac{z_3(z_1-z_2)}
 {2(z_1-z_3)(z_2-z_3)}
 =\frac{1}{2}\frac{S_{12}}{S_{23}S_{31}}.
 \label{eq:MCS3BBchiAngular}
\end{equation}

The resulting Carrollian three-point function is
\begin{equation}
 \mathcal G_{++-}
 =C_{BB\chi}
 \frac{S_{12}}{S_{23}S_{31}}\,
 e^{i(\omega_1^*+m)u_1
   +i(\omega_2^*+m)u_2
   -i(\omega_3^*+M)u_3}.
 \label{eq:MCS3BBchiCarroll}
\end{equation}
The quantum numbers prescribed by the bulk-to-boundary
dictionary are
\begin{subequations}\label{eq:MCS3BBchiMatchWeights}
\begin{align}
 (\Delta_1,\Delta_2,\Delta_3)&=(0,0,1),\\
 (\xi_1,\xi_2,\xi_3)&=(-m,-m,M).
\end{align}
\end{subequations}
For these values, the global Carrollian Ward identities
fix the generic-angle, non-contact three-point correlator
to have precisely the angular and time dependence found
in \eqref{eq:MCS3BBchiCarroll}, up to an overall coefficient.

\subsubsection{Two massless scalars and an outgoing massive graviton}

We now consider a three-point amplitude involving the massive
spin-two excitation of topologically massive gravity (TMG).
As discussed earlier, TMG propagates a single massive graviton
of mass $\mu>0$, whose helicity is determined by the sign of
the gravitational Chern-Simons coupling. We choose the
positive-helicity mode, $s=+2$, throughout this example. A massless real scalar $\Phi$ can be minimally coupled to
gravity. Expanding the metric around Minkowski spacetime,
\begin{equation}
 g_{\mu\nu}=\eta_{\mu\nu}+\kappa h_{\mu\nu},
\end{equation}
the cubic interaction is
\begin{equation}
 \mathcal L_{\Phi\Phi h}
 =\frac{\kappa}{2}h_{\mu\nu}
 \left(
 \partial^\mu\Phi\,\partial^\nu\Phi
 -\frac12\eta^{\mu\nu}(\partial\Phi)^2
 \right),
\end{equation}

Let us consider the process
$\Phi(k_1)+\Phi(k_2)\to h(p_3)$, with
\begin{equation}
 k_1^2=k_2^2=0,\qquad
 p_3^2=-\mu^2,\qquad
 k_1+k_2=p_3.
\end{equation}
The corresponding stripped tree-level amplitude is
\begin{equation}
 \mathcal M_3^{\Phi\Phi h}
 =\kappa\,\epsilon_{3,\mu\nu}k_1^\mu k_2^\nu,
\end{equation}
where $\epsilon_{3,\mu\nu}$ denotes the transverse and
traceless graviton polarisation tensor.

We use the complex momentum parametrisation introduced
earlier, with
\begin{equation}
 k_i^\mu=\omega_iq_i^\mu,\qquad
 p_3^\mu=(\omega_3+\mu)q_3^\mu
       +i\mu\partial_{\phi_3}q_3^\mu.
\end{equation}
For the positive-helicity graviton, we choose
\begin{equation}
 e_{3,+}^\mu=\frac{\omega_3}{\mu}q_3^\mu,
 \qquad
 \epsilon_{3,+}^{\mu\nu}
 =e_{3,+}^\mu e_{3,+}^\nu.
\end{equation}
Using $q_i\cdot q_j=-S_{ij}^2/2$, the helicity
amplitude becomes
\begin{equation}
 \mathcal M_{3,+}^{\Phi\Phi h}
 =\frac{\kappa}{4\mu^2}
 \omega_1\omega_2\omega_3^2
 S_{13}^2S_{23}^2.
\end{equation}

We now transform this amplitude into the Carrollian basis.
For the frequency assignment
$\boldsymbol{\sigma}=(-,-,+)$, the operator content is
\begin{equation}
 \mathcal O^-_{1,0}(u_1,\phi_1),\qquad
 \mathcal O^-_{1,0}(u_2,\phi_2),\qquad
 \mathcal O^+_{-1,-\mu}(u_3,\phi_3).
\end{equation}
The corresponding three-point function is
\begin{align}
 G_{--+}^{\Phi\Phi h}
 ={}&\mathcal N_+\int_0^\infty
 d\omega_1\,d\omega_2\,\frac{d\omega_3}{\omega_3^2}\,
 e^{-i\omega_1u_1-i\omega_2u_2
   +i(\omega_3+\mu)u_3}
 \nonumber\\
 &\times(2\pi)^3\delta^{(3)}(k_1+k_2-p_3)
 \mathcal M_{3,+}^{\Phi\Phi h}.
\end{align}
The inverse-square frequency weight is fixed by the
scaling dimension $\Delta_3=-1$. It cancels the
$\omega_3^2$ dependence of the helicity amplitude.
Furthermore, momentum conservation implies
\begin{equation}
 (k_1+k_2)^2=-\mu^2
 \quad\Longrightarrow\quad
 \omega_1\omega_2S_{12}^2=\mu^2.
\end{equation}
Consequently, the amplitude factor in the integrand
simplifies to
\begin{equation}
 \frac{\mathcal M_{3,+}^{\Phi\Phi h}}{\omega_3^2}
 =\frac{\kappa}{4}
 \frac{S_{13}^2S_{23}^2}{S_{12}^2}.
\end{equation}

The momentum-conservation constraints can be solved
algebraically in the complex momentum variables.
Writing $z_i=e^{i\phi_i}$ and $z_{ij}=z_i-z_j$,
their solution is
\begin{subequations}
\begin{align}
 \omega_1^*
 &=\mu\frac{z_1z_{23}}{z_{12}z_{13}},
 \\[2pt]
 \omega_2^*
 &=-\mu\frac{z_2z_{13}}{z_{12}z_{23}},
 \\[2pt]
 \omega_3^*
 &=\mu\frac{z_3(z_1+z_2)-2z_1z_2}
 {z_{13}z_{23}}.
\end{align}
\end{subequations}
As in the previous examples, the corresponding
oriented Jacobian is, up to an overall sign,
\begin{equation}
 J=\frac{z_{12}z_{13}z_{23}}{z_1z_2z_3}.
\end{equation}
We finally obtain
\begin{equation}
 G_{--+}^{\Phi\Phi h}
 =C_+\frac{S_{23}S_{31}}{S_{12}^3}
 \exp\left[
 -i\omega_1^*u_1-i\omega_2^*u_2
 +i(\omega_3^*+\mu)u_3
 \right],
\end{equation}
where the overall coefficient $C_+$ includes the
constant angular phase associated with the oriented
Jacobian. For this configuration, the Carrollian primaries carry
the quantum numbers
\begin{equation}
 \begin{aligned}
 (\Delta_1,\Delta_2,\Delta_3)&=(1,1,-1),\quad
 (\xi_1,\xi_2,\xi_3)&=(0,0,-\mu).
 \end{aligned}
\end{equation}
The angular prefactor obtained from the amplitude is
consistent with these scaling dimensions, while the
supertranslation Ward identities are satisfied by the
signed frequencies
\begin{equation}
 (\alpha_1,\alpha_2,\alpha_3)
 =(-\omega_1^*,-\omega_2^*,\omega_3^*+\mu).
\end{equation}
This provides a further consistency check of the
bulk-to-boundary correspondence, now involving a massive
spin-two excitation coupled to massless scalars.

\subsubsection{Two massless scalars and an incoming massive graviton}

We now consider the opposite frequency assignment
$\boldsymbol{\sigma}=(+,+,-)$, corresponding to an
incoming massive graviton and two outgoing massless
scalars. The momentum-conservation condition remains
$k_1+k_2=p_3$, but the graviton is now represented by
the negative-frequency Carrollian primary
$\mathcal O^-_{3,+\mu}$. The corresponding operator
content is
\begin{equation}
 \mathcal O^+_{1,0}(u_1,\phi_1),\qquad
 \mathcal O^+_{1,0}(u_2,\phi_2),\qquad
 \mathcal O^-_{3,+\mu}(u_3,\phi_3).
\end{equation}

For the negative-frequency graviton, we use the dual
helicity polarisation rather than the positive-frequency
frame employed above. It is given by
\begin{equation}
 e_{3,-}^\mu
 =\frac{\omega_3+2\mu}{\mu}q^\mu(w_3),
 \qquad
 w_3=\frac{\omega_3z_3}{\omega_3+2\mu}.
\end{equation}
Here $q^\mu(w)$ denotes the analytic continuation of
the null vector to a complex angular coordinate. The
polarisation satisfies
\begin{equation}
 p_3\cdot e_{3,-}=0,\qquad
 e_{3,-}^2=0,\qquad
 e_{3,+}\cdot e_{3,-}=2.
\end{equation}
The corresponding graviton polarisation tensor is
$\epsilon_{3,-}^{\mu\nu}=e_{3,-}^\mu e_{3,-}^\nu$,
and the stripped three-point amplitude becomes
\begin{equation}
 \mathcal M_{3,-}^{\Phi\Phi h}
 =\kappa(e_{3,-}\cdot k_1)(e_{3,-}\cdot k_2).
\end{equation}

The Carrollian transform is
\begin{align}
 G_{++-}^{\Phi\Phi h}
 ={}&\mathcal N_-\int_0^\infty
 d\omega_1\,d\omega_2\,d\omega_3\,
 \omega_3^2\,
 e^{i\omega_1u_1+i\omega_2u_2
   -i(\omega_3+\mu)u_3}
 \nonumber\\
 &\times(2\pi)^3\delta^{(3)}(k_1+k_2-p_3)
 \mathcal M_{3,-}^{\Phi\Phi h}.
\end{align}
Unlike the positive-frequency case, the graviton
transform now carries the weight $\omega_3^2$,
corresponding to $\Delta_3=3$.

The momentum-conservation constraints have the same
roots $\omega_i^*$ and Jacobian $J$ as in the preceding
subsection. To evaluate the polarisation numerator,
we use
\begin{equation}
 q(z_i)\cdot q(w_3)
 =\frac{(z_i-w_3)^2}{2z_iw_3}.
\end{equation}
On the conservation surface, the two contractions
simplify to
\begin{subequations}
\begin{align}
 (e_{3,-}\cdot k_1)_*
 &=-\frac{\mu z_3z_{12}}{2D},\\[2pt]
 (e_{3,-}\cdot k_2)_*
 &=\frac{\mu z_3z_{12}}{2D},
\end{align}
\end{subequations}
where
\begin{equation}
 D=2z_1z_2-z_3(z_1+z_2)
 =-\frac{\omega_3^*}{\mu}z_{13}z_{23}.
\end{equation}
Combining these expressions with the frequency weight
from the Carrollian transform gives
\begin{equation}
 \left.
 \omega_3^2\mathcal M_{3,-}^{\Phi\Phi h}
 \right|_*
 =-\frac{\kappa\mu^4}{4}
 \frac{z_3^2z_{12}^2}{z_{13}^2z_{23}^2}.
\end{equation}
Thus the additional powers of $\omega_3$ cancel
against those appearing in the dual polarisation
contractions. The final three-point function is given by
\begin{equation}
 G_{++-}^{\Phi\Phi h}
 =C_-\frac{S_{12}}{S_{23}^3S_{31}^3}
 \exp\left[
 i\omega_1^*u_1+i\omega_2^*u_2
 -i(\omega_3^*+\mu)u_3
 \right],
\end{equation}
where the overall coefficient $C_-$ includes the
mass-dependent factor and the phase arising from
the Jacobian. It is straightforward to veify that the resulting angular structure is consistent with the values of the boundary quantum numbers prescribed in previous section.

The two frequency assignments correspond to inverse scattering
processes related by the combined parity and time-reversal
symmetry of TMG. Although the gravitational Chern-Simons term
breaks parity and time reversal separately, their combination
is preserved and leaves the physical graviton helicity
unchanged. The resulting Carrollian correlators involve
different scaling dimensions and dual polarisation frames,
reflecting the interchange of positive- and negative-frequency
sectors. Establishing their precise relation under the
corresponding anti-unitary transformation of Carrollian
operators would provide an additional consistency check
of the bulk-to-boundary dictionary.

\subsubsection{Two massive gravitons and a massive scalar}
\label{sssec:TMGtwoGravitonScalar}

As a final three-point example, we consider an interaction
involving two massive gravitons in topologically massive gravity
and a real massive scalar field $\chi$. We introduce a higher-derivative coupling of the
scalar to the curvature-squared invariant familiar from
new massive gravity,
\begin{equation}
 \mathcal L_{\mathrm{int}}
 =\lambda\sqrt{-g}\,\chi
 \left(R_{\mu\nu}R^{\mu\nu}-\frac38 R^2\right),
 \label{eq:TMGchiHHInteraction}
\end{equation}
where $\lambda$ is a coupling constant. This interaction
supplements the TMG action and allows us to investigate a
three-point amplitude containing two propagating spin-two
particles. Unlike the cubic self-interaction of three
equal-mass gravitons, the corresponding decay process can
be realised with real on-shell momenta for a sufficiently
heavy scalar.

To identify the cubic vertex, we expand the metric around
Minkowski spacetime,
\begin{equation}
 g_{\mu\nu}=\eta_{\mu\nu}+\kappa h_{\mu\nu},
\end{equation}
and take the scalar background to vanish. Since the
background curvature is zero, the leading interaction
containing one scalar and two gravitons is
\begin{equation}
 \mathcal L_{\chi hh}^{(3)}
 =\lambda\kappa^2\chi
 \left[
 R_{\mu\nu}^{(1)}[h]R^{(1)\mu\nu}[h]
 -\frac38\bigl(R^{(1)}[h]\bigr)^2
 \right],
 \label{eq:TMGchiHHCubic}
\end{equation}
where the linearised curvatures are defined without the
overall factor of $\kappa$. In transverse-traceless gauge,
\begin{equation}
 \partial^\mu h_{\mu\nu}=0,\qquad
 h^\mu{}_\mu=0,
\end{equation}
they reduce to
\begin{equation}
 R_{\mu\nu}^{(1)}[h]=-\frac12\Box h_{\mu\nu},
 \qquad R^{(1)}[h]=0.
\end{equation}
Consequently, the cubic interaction simplifies to
\begin{equation}
 \mathcal L_{\chi hh}^{(3)}
 =\frac{\lambda\kappa^2}{4}\,
 \chi\,(\Box h_{\mu\nu})(\Box h^{\mu\nu}).
 \label{eq:TMGchiHHVertex}
\end{equation}
For the propagating massive TMG mode,
$(\Box-\mu^2)h_{\mu\nu}=0$, so that on shell the
interaction is equivalent to
\begin{equation}
 \left.\mathcal L_{\chi hh}^{(3)}\right|_{\mathrm{on\ shell}}
 =\frac{\lambda\kappa^2\mu^4}{4}
 \chi h_{\mu\nu}h^{\mu\nu}.
\end{equation}

We consider the decay
\begin{equation}
 \chi(P)\longrightarrow h(p_1)+h(p_2),
 \qquad P=p_1+p_2,
\end{equation}
with
\begin{equation}
 p_1^2=p_2^2=-\mu^2,\qquad P^2=-M^2.
\end{equation}
Here $\mu$ is the TMG graviton mass and $M$ is the
scalar mass. Real positive-energy kinematics requires
$M\geq 2\mu$, with a nontrivial decay possible for
$M>2\mu$.

The two gravitons have the same physical helicity
$s=+2$, corresponding to the choice of sign of the
gravitational Chern--Simons coupling. Writing their
polarisation tensors as
\begin{equation}
 \varepsilon_i^{\mu\nu}=e_i^\mu e_i^\nu,
 \qquad i=1,2,
\end{equation}
the cubic vertex gives the reduced amplitude
\begin{equation}
 \mathcal M_3^{\chi hh}
 =\frac{\lambda\kappa^2\mu^4}{2}
 \varepsilon_{1\mu\nu}\varepsilon_2^{\mu\nu}
 =\frac{\lambda\kappa^2\mu^4}{2}
 (e_1\cdot e_2)^2,
 \label{eq:TMGchiHHAmplitude}
\end{equation}
where the overall Feynman-rule phase has been suppressed.
The factor of two arises from the two identical graviton
fields in the cubic interaction.

We now express this amplitude in the complex momentum
parametrisation introduced earlier. The frequency
assignment for the decay is
$\boldsymbol{\sigma}=(+,+,-)$, with the two outgoing
gravitons represented by the positive-frequency
helicity frames
\begin{equation}
 e_i^\mu=\frac{\omega_i}{\mu}q_i^\mu,
 \qquad i=1,2.
\end{equation}
Using
\begin{equation}
 q_1\cdot q_2=-\frac12 S_{12}^2,
 \qquad
 S_{ij}=2\sin\frac{\varphi_i-\varphi_j}{2},
\end{equation}
the reduced amplitude becomes
\begin{equation}
 \mathcal M_3^{\chi hh}
 =\frac{\lambda\kappa^2}{8}
 \omega_1^2\omega_2^2 S_{12}^4.
 \label{eq:TMGchiHHReducedAmplitude}
\end{equation}

The corresponding Carrollian primary operators are
\begin{equation}
 \begin{aligned}
 &\mathcal O^+_{-1,-\mu}(u_1,\varphi_1),\qquad
 \mathcal O^+_{-1,-\mu}(u_2,\varphi_2),
 &\mathcal O^-_{1,+M}(u_3,\varphi_3),
 \end{aligned}
 \label{eq:TMGchiHHPrimaries}
\end{equation}
whose representation labels are 
\begin{equation}
 \begin{aligned}
 (\Delta_1,\Delta_2,\Delta_3)=(-1,-1,1),\quad
 (\xi_1,\xi_2,\xi_3)=(-\mu,-\mu,+M).
 \end{aligned}
\end{equation}
The three-point Carrollian transform is therefore
\begin{align}
 \mathcal G_{++-}^{\chi hh}
 ={}&\mathcal N_{\chi hh}
 \int_0^\infty
 \frac{d\omega_1}{\omega_1^2}
 \frac{d\omega_2}{\omega_2^2}
 d\omega_3\,
 e^{i(\omega_1+\mu)u_1
   +i(\omega_2+\mu)u_2
   -i(\omega_3+M)u_3}
 \nonumber\\
 &\times(2\pi)^3
 \delta^{(3)}(p_1+p_2-P)
 \mathcal M_3^{\chi hh}.
 \label{eq:TMGchiHHTransform}
\end{align}
The inverse-square frequency weights associated with
the two spin-two primaries exactly cancel the factors
$\omega_1^2\omega_2^2$ in the amplitude.

To evaluate the remaining integral, we introduce
$z_i=e^{i\varphi_i}$. The complexified momentum
conservation equations are
\begin{equation}
 \begin{aligned}
 C_0&=\omega_1+\omega_2-\omega_3+2\mu-M,\\
 C_+&=\omega_1z_1+\omega_2z_2-\omega_3z_3,\\
 C_-&=\frac{\omega_1+2\mu}{z_1}
     +\frac{\omega_2+2\mu}{z_2}
     -\frac{\omega_3+2M}{z_3}.
 \end{aligned}
 \label{eq:TMGchiHHConstraints}
\end{equation}
For distinct $z_i$, these equations have the
algebraic solution
\begin{subequations}
\label{eq:TMGchiHHRoots}
\begin{align}
 \omega_1^*
 &=\frac{
 2\mu z_2(z_1-z_3)+Mz_1(z_2-z_3)}
 {(z_1-z_2)(z_1-z_3)},\\
 \omega_2^*
 &=-\frac{
 2\mu z_1(z_2-z_3)+Mz_2(z_1-z_3)}
 {(z_1-z_2)(z_2-z_3)},\\
 \omega_3^*
 &=M\frac{
 z_3(z_1+z_2)-2z_1z_2}
 {(z_1-z_3)(z_2-z_3)}.
\end{align}
\end{subequations}
The corresponding Jacobian is, up to the orientation
of the complex conservation constraints,
\begin{equation}
 J=\frac{z_{12}z_{13}z_{23}}{z_1z_2z_3}
 \propto S_{12}S_{13}S_{23}.
 \label{eq:TMGchiHHJacobian}
\end{equation}

After localising the three frequency integrals,
the remaining angular dependence is
\begin{equation}
 \frac{S_{12}^4}{J}
 \propto\frac{S_{12}^3}{S_{23}S_{31}}.
\end{equation}
We thus obtain the Carrollian three-point structure
\begin{equation}
 \begin{aligned}
 \mathcal G_{++-}^{\chi hh}
 ={}&C_{\chi hh}^{\mathrm{(3pt)}}
 \frac{S_{12}^3}{S_{23}S_{31}}\\
 &\times
 \exp\left[
 i(\omega_1^*+\mu)u_1
 +i(\omega_2^*+\mu)u_2
 -i(\omega_3^*+M)u_3
 \right],
 \end{aligned}
 \label{eq:TMGchiHHCarroll}
\end{equation}
where $C_{\chi hh}^{\mathrm{(3pt)}}$ absorbs the coupling, normalisation constants.

This result agrees with the general structure
dictated by global Carrollian symmetry. In particular,
the scaling dimensions $(-1,-1,1)$ determine the
angular prefactor
\begin{equation}
 \frac{1}{
 S_{12}^{\Delta_1+\Delta_2-\Delta_3}
 S_{23}^{\Delta_2+\Delta_3-\Delta_1}
 S_{31}^{\Delta_3+\Delta_1-\Delta_2}}
 =\frac{S_{12}^3}{S_{23}S_{31}}.
\end{equation}
Furthermore, defining
$\alpha_i=\sigma_i(\omega_i^*+m_i)$,
where $(m_1,m_2,m_3)=(\mu,\mu,M)$,
the conservation conditions become
\begin{equation}
 \sum_i\alpha_i=0,\qquad
 \sum_i z_i(\alpha_i+\xi_i)=0,\qquad
 \sum_i z_i^{-1}(\alpha_i-\xi_i)=0,
\end{equation}
which are precisely the three supertranslation
Ward identities. The example thus illustrates how an interaction
containing two massive spin-two particles is encoded
in a Carrollian three-point function.

\subsection{Four point amplitude}
\label{sssec:fourmassivescalars}

We now turn to four-point amplitudes, which are of particular
interest since the corresponding Carrollian correlation functions
are no longer entirely determined by global conformal Carroll
symmetry. While the global Ward identities fix the coordinate
dependence up to an arbitrary function of two independent
Carrollian cross-ratios, the functional dependence on these
cross-ratios encodes the dynamics of the bulk theory. This
distinction is also manifest in the amplitude dictionary. In three
bulk dimensions, momentum conservation imposes three independent
constraints on the four external frequency variables, leaving a
single frequency integration in the modified Mellin transform.

We illustrate this structure through two examples, namely,
massive scalar exchange in a theory with a cubic scalar interaction
and Maxwell--Chern--Simons gauge boson exchange between charged
massive scalars. Since the external particles in both examples
have the same mass and spin, their associated Carrollian quantum
numbers are identical. This allows us to isolate the common
symmetry-fixed prefactor and demonstrate explicitly how the
nature of the bulk interaction and the spin of the exchanged
particle are encoded in the resulting functions of the
Carrollian cross-ratios.

\subsubsection{Four massive scalars with scalar exchange}
\label{sssec:fourScalarExchange}

\begin{figure}[H]
\centering
\begin{tikzpicture}[
    line cap=round, line join=round,
    scalar/.style={line width=0.85pt},
    vertex/.style={circle, fill=black, inner sep=1.7pt},
    every node/.style={font=\small}
]
\begin{scope}[shift={(0,0)}]
  \draw[scalar] (-1.28, 0.88) -- (-0.48,0);
  \draw[scalar] (-1.28,-0.88) -- (-0.48,0);
  \draw[scalar] (-0.48,0) -- (0.48,0);
  \draw[scalar] (0.48,0) -- (1.28, 0.88);
  \draw[scalar] (0.48,0) -- (1.28,-0.88);
  \node[vertex] at (-0.48,0) {};
  \node[vertex] at (0.48,0) {};
  \node[above] at (-1.28,0.88) {$p_1$};
  \node[below] at (-1.28,-0.88) {$p_2$};
  \node[above] at (1.28,0.88) {$p_3$};
  \node[below] at (1.28,-0.88) {$p_4$};
  \node[above] at (0,0.10) {$Q_s$};
  \node at (0,-1.34) {$(s)$};
\end{scope}
\begin{scope}[shift={(4.5,0)}]
  \draw[scalar] (-1.28, 0.88) -- (0, 0.43);
  \draw[scalar] (0,0.43) -- (1.28,0.88);
  \draw[scalar] (0,0.43) -- (0,-0.43);
  \draw[scalar] (-1.28,-0.88) -- (0,-0.43);
  \draw[scalar] (0,-0.43) -- (1.28,-0.88);
  \node[vertex] at (0,0.43) {};
  \node[vertex] at (0,-0.43) {};
  \node[above] at (-1.28,0.88) {$p_1$};
  \node[below] at (-1.28,-0.88) {$p_2$};
  \node[above] at (1.28,0.88) {$p_3$};
  \node[below] at (1.28,-0.88) {$p_4$};
  \node[right] at (0.10,0) {$Q_t$};
  \node at (0,-1.34) {$(t)$};
\end{scope}
\begin{scope}[shift={(9,0)}]
  \draw[scalar] (-1.28, 0.88) -- (0,0.43);
  \draw[scalar] (0,0.43) -- (1.28,0.88);
  \draw[scalar] (0,0.43) -- (0,-0.43);
  \draw[scalar] (-1.28,-0.88) -- (0,-0.43);
  \draw[scalar] (0,-0.43) -- (1.28,-0.88);
  \node[vertex] at (0,0.43) {};
  \node[vertex] at (0,-0.43) {};
  \node[above] at (-1.28,0.88) {$p_1$};
  \node[below] at (-1.28,-0.88) {$p_2$};
  \node[above] at (1.28,0.88) {$p_4$};
  \node[below] at (1.28,-0.88) {$p_3$};
  \node[right] at (0.10,0) {$Q_u$};
  \node at (0,-1.34) {$(u)$};
\end{scope}
\end{tikzpicture}
\caption{Tree-level four-point diagrams for a real massive scalar with a cubic
$\Phi^3$ interaction. The internal scalar momenta are
$Q_s=p_1+p_2$, $Q_t=p_1-p_3$, and $Q_u=p_1-p_4$.
All three pairings are allowed because the external scalar is real.}
\label{fig:fourScalarExchangeDiagrams}
\end{figure}
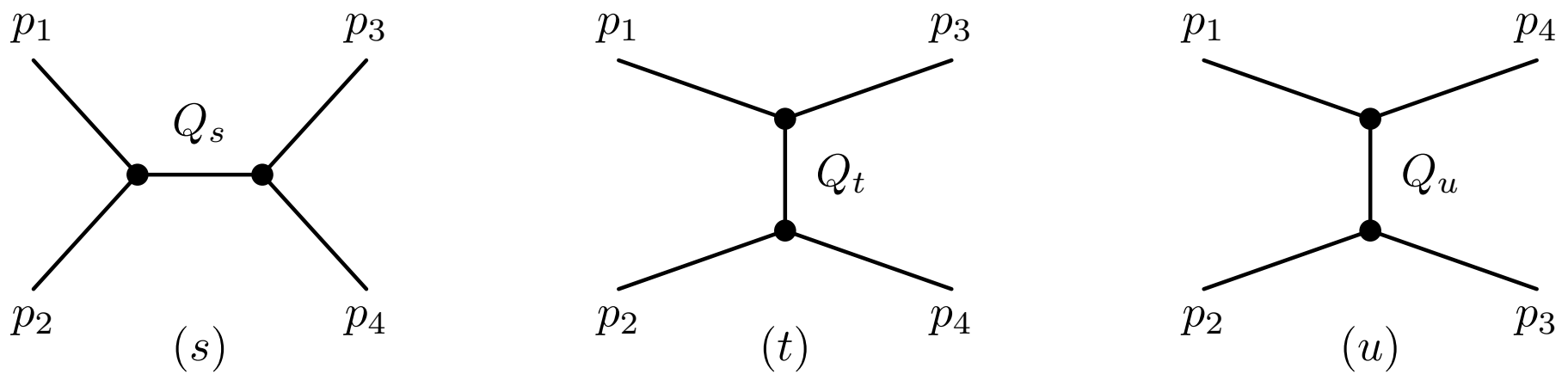

Consider a real scalar field $\Phi$ of mass $m>0$ with cubic interaction,
\begin{equation}
 \mathcal L_{\Phi^3}
 =-\frac12(\partial\Phi)^2-\frac12m^2\Phi^2
 -\frac{g_3}{3!}\Phi^3.
 \label{eq:fourNewCubicLag}
\end{equation}
We study $\Phi(p_1)+\Phi(p_2)\to\Phi(p_3)+\Phi(p_4)$, with
$p_i^2=-m^2$ and $p_1+p_2=p_3+p_4$. The Mandelstam variables, in our
mostly-plus metric convention, are
\begin{equation}
 s=(p_1+p_2)^2,\qquad
 t=(p_1-p_3)^2,\qquad
 u=(p_1-p_4)^2,\qquad s+t+u=-4m^2.
 \label{eq:fourNewMandel}
\end{equation}
At tree level there are three exchange diagrams, corresponding to
the $s$-, $t$- and $u$-channel pairings, shown in
Fig.~\ref{fig:fourScalarExchangeDiagrams}.

Since each cubic vertex has a momentum-independent numerator,
the stripped amplitude is
\begin{equation}
 \mathcal M_4^{(0)}
 =g_3^2\left[
 \frac{1}{s+m^2-i0}
 +\frac{1}{t+m^2-i0}
 +\frac{1}{u+m^2-i0}\right],
 \label{eq:fourNewScalarExchange}
\end{equation}
up to an overall convention-dependent phase.

For the frequency assignment $\boldsymbol\sigma=(-,-,+,+)$, the four
external scalar operators have the quantum numbers
\begin{equation}
 \Delta_i=1,\qquad
 (\xi_1,\xi_2,\xi_3,\xi_4)=(m,m,-m,-m).
 \label{eq:fourNewWeights}
\end{equation}
The prescription derived earlier expresses the corresponding
Carrollian four-point correlator as
\begin{align}
 \mathcal G_4
 ={}&\mathcal N_4\int_0^\infty\prod_{i=1}^4d\omega_i\,
 e^{i\sum_i\sigma_i(\omega_i+m)u_i}\nonumber\\
 &\times(2\pi)^3\delta^{(3)}(p_1+p_2-p_3-p_4)
 \mathcal M_4^{(0)}(p_i),
 \label{eq:fourNewTransform}
\end{align}
As in the three-point examples, momentum conservation is understood
algebraically on a complexified momentum shell. To solve these equations, let us recall the notation
$z_i=e^{i\phi_i}$, $\alpha_i=\sigma_i(\omega_i+m)$ and
$\xi_i=-\sigma_i m$. The three equations become
\begin{equation}
 \sum_{i=1}^4\alpha_i=0,\qquad
 \sum_{i=1}^4 z_i(\alpha_i+\xi_i)=0,\qquad
 \sum_{i=1}^4 z_i^{-1}(\alpha_i-\xi_i)=0.
 \label{eq:fourNewConstraints}
\end{equation}
For four frequencies and three independent constraints, one free
parameter remains. For convenience, we introduce the two global
Carrollian invariants
\begin{equation}
 x=\frac{S_{12}S_{34}}{S_{13}S_{24}},\qquad
 \mathcal T=u_{12}c_{12}+u_{34}c_{34}
 -u_{13}c_{13}-u_{24}c_{24},
 \label{eq:fourNewCrossRatios}
\end{equation}
where $S_{ij}=2\sin(\phi_{ij}/2)$ and
$c_{ij}=\cot(\phi_{ij}/2)$.

Choosing the remaining parameter to be $q$, the general solution of
\eqref{eq:fourNewConstraints} can be written as
\begin{subequations}\label{eq:fourNewAlpha}
\begin{align}
 \alpha_1(q)&=imc_{12}+q(c_{12}-c_{13}),\\
 \alpha_2(q)&=-imc_{12}-q(c_{12}+c_{24}),\\
 \alpha_3(q)&=-imc_{34}+q(c_{34}+c_{13}),\\
 \alpha_4(q)&=imc_{34}+q(c_{24}-c_{34}).
\end{align}
\end{subequations}
The $q$-independent terms solve the inhomogeneous equations, while the
$q$-dependent terms span their one-dimensional kernel. Accordingly,
the Fourier phase factorises into
\begin{equation}
 e^{i\sum_i\alpha_i(q)u_i}
 =e^{-mu_{12}c_{12}+mu_{34}c_{34}}e^{iq\mathcal T}.
 \label{eq:fourNewPhase}
\end{equation}
The measure follows by eliminating three frequencies at fixed
$\alpha_4$. The corresponding determinant and one-dimensional
measure are
\begin{subequations}\label{eq:fourNewMeasure}
\begin{align}
 J_{123}
 &=\det\!\begin{pmatrix}
 1&1&1\\ z_1&z_2&z_3\\
 z_1^{-1}&z_2^{-1}&z_3^{-1}
 \end{pmatrix}
 =iS_{12}S_{13}S_{23},
 \label{eq:fourNewJ}\\[3pt]
 \frac{d\alpha_4}{J_{123}}
 &=\frac{2ix}{S_{12}^2S_{34}^2}\,dq.
\end{align}
\end{subequations}
The overall constant factors is absorbed into
the constant $\widetilde{\mathcal N}_4$.

On the solution \eqref{eq:fourNewAlpha}, the Mandelstam invariants
become functions of $q$ and the angular cross-ratio $x$,
\begin{subequations}\label{eq:fourNewMandelQ}
\begin{align}
 s(q)&=4(1-x)q^2,\\
 t(q)&=-\frac4x\bigl[m^2+(1-x)q^2\bigr],\\
 u(q)&=\frac{4(1-x)}x\bigl[m^2+(1-x)q^2\bigr].
\end{align}
\end{subequations}
They satisfy $s(q)+t(q)+u(q)=-4m^2$, as required.
Defining the scalar-exchange kernel
\begin{equation}
 \mathcal R_0(q,x)
 =\frac{1}{s(q)+m^2-i0}
 +\frac{1}{t(q)+m^2-i0}
 +\frac{1}{u(q)+m^2-i0},
 \label{eq:fourNewScalarKernel}
\end{equation}
we arrive at the Carrollian four-point correlator
\begin{equation}
 \mathcal G_4
 =\widetilde{\mathcal N}_4.g_3^2
 \frac{x\,e^{-mu_{12}c_{12}+mu_{34}c_{34}}}
 {S_{12}^2S_{34}^2}
 \int dq\,e^{iq\mathcal T}\mathcal R_0(q,x).
 \label{eq:fourNewScalarReduced}
\end{equation}
The interaction enters through the three scalar propagator poles in
$\mathcal R_0$, while the remaining prefactor is determined by the
external Carrollian quantum numbers.

\subsubsection{Four massive scalars with spin-one exchange}
\label{sssec:fourMCSExchange}

We now replace the exchanged scalar by a massive spin-one gauge field.
Consider a complex scalar $\Psi$ of mass $m$, minimally coupled to an
Abelian Maxwell--Chern--Simons (MCS) field of mass $\mu$ and fixed
helicity $h=\pm1$. The Lagrangian is
\begin{equation}
 \begin{aligned}
 \mathcal L_{\mathrm{MCS+matter}}
 &=-\frac14F_{\mu\nu}F^{\mu\nu}
 +\frac{h\mu}{2}\epsilon^{\mu\nu\rho}
 A_\mu\partial_\nu A_\rho
 -|D\Psi|^2-m^2|\Psi|^2,\\
 D_\mu\Psi&=(\partial_\mu-ieA_\mu)\Psi.
 \end{aligned}
 \label{eq:fourNewMCSLag}
\end{equation}
The cubic interaction
$ieA_\mu(\Psi\partial^\mu\Psi^*-\Psi^*\partial^\mu\Psi)$
couples the gauge field to a conserved scalar current. The quartic
term $-e^2A^2|\Psi|^2$ does not contribute to four-scalar
scattering at tree level and order $e^2$.

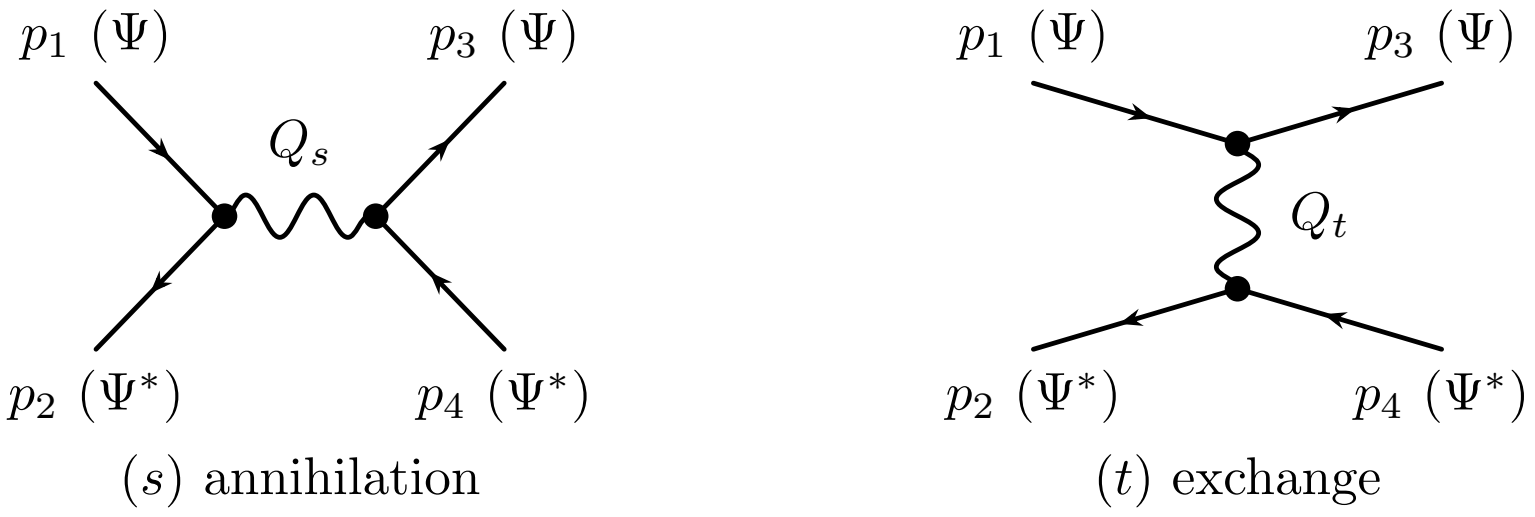
\begin{figure}[H]
\centering
\begin{tikzpicture}[
    line cap=round, line join=round,
    scalar/.style={line width=0.9pt},
    charge/.style={line width=0.9pt, postaction={decorate},
      decoration={markings,mark=at position 0.58 with {\arrow{Stealth[length=1.5mm,width=1.15mm]}}}},
    vector/.style={line width=0.9pt,decorate,
      decoration={snake,amplitude=1.4mm,segment length=4.5mm}},
    vertex/.style={circle,fill=black,inner sep=1.7pt},
    every node/.style={font=\small}
]
\begin{scope}[shift={(0,0)}]
  \draw[charge] (-1.35,0.88) -- (-0.50,0);  
  \draw[charge] (-0.50,0) -- (-1.35,-0.88); 
  \draw[vector] (-0.50,0) -- (0.50,0);
  \draw[charge] (0.50,0) -- (1.35,0.88);   
  \draw[charge] (1.35,-0.88) -- (0.50,0); 
  \node[vertex] at (-0.50,0) {};
  \node[vertex] at (0.50,0) {};
  \node[above] at (-1.35,0.88) {$p_1\ (\Psi)$};
  \node[below] at (-1.35,-0.88) {$p_2\ (\Psi^*)$};
  \node[above] at (1.35,0.88) {$p_3\ (\Psi)$};
  \node[below] at (1.35,-0.88) {$p_4\ (\Psi^*)$};
  \node[above] at (0,0.19) {$Q_s$};
  \node at (0,-1.75) {$(s)$ annihilation};
\end{scope}
\begin{scope}[shift={(6.2,0)}]
  \draw[charge] (-1.35,0.88) -- (0,0.48);  
  \draw[charge] (0,0.48) -- (1.35,0.88);   
  \draw[vector] (0,0.48) -- (0,-0.48);
  \draw[charge] (0,-0.48) -- (-1.35,-0.88); 
  \draw[charge] (1.35,-0.88) -- (0,-0.48);  
  \node[vertex] at (0,0.48) {};
  \node[vertex] at (0,-0.48) {};
  \node[above] at (-1.35,0.88) {$p_1\ (\Psi)$};
  \node[below] at (-1.35,-0.88) {$p_2\ (\Psi^*)$};
  \node[above] at (1.35,0.88) {$p_3\ (\Psi)$};
  \node[below] at (1.35,-0.88) {$p_4\ (\Psi^*)$};
  \node[right] at (0.21,0) {$Q_t$};
  \node at (0,-1.75) {$(t)$ exchange};
\end{scope}
\end{tikzpicture}
\caption{Allowed tree-level MCS gauge-boson exchange diagrams for
$\Psi(p_1)+\Psi^*(p_2)\to\Psi(p_3)+\Psi^*(p_4)$.
The wavy internal lines represent the full off-shell MCS propagator,
with $Q_s=p_1+p_2$ and $Q_t=p_1-p_3$.
The arrows on the charged scalar lines indicate charge flow, not momentum flow.
There is no independent $u$-channel diagram because the cubic $A\Psi\Psi^*$
vertex conserves the scalar charge.}
\label{fig:fourMCSExchangeDiagrams}
\end{figure}

In the following we shall consider the charge-ordered process
$\Psi(p_1)+\Psi^*(p_2)\to\Psi(p_3)+\Psi^*(p_4)$.
Charge conservation at the cubic vertices allows $s$-channel
annihilation and $t$-channel exchange, as shown in
Fig.~\ref{fig:fourMCSExchangeDiagrams}. There is no independent
$u$-channel diagram: emission or absorption of the neutral gauge
field cannot turn a scalar into its antiparticle.

For the two diagrams, introduce the internal momenta and conserved
currents
\begin{equation}
 \begin{aligned}
 Q_t&=p_1-p_3, &J_t&=p_1+p_3, &K_t&=p_2+p_4,\\
 Q_s&=p_1+p_2, &J_s&=p_1-p_2, &K_s&=p_3-p_4.
 \end{aligned}
 \label{eq:fourNewCurrents}
\end{equation}
The internal gauge field is off shell. Accordingly, we use the full
MCS propagator rather than an on-shell helicity projector. Between
conserved currents its relevant part is, up to an overall phase,
\begin{equation}
 \mathcal D_{\mu\nu}(Q)
 =\frac{1}{Q^2+\mu^2-i0}
 \left[
 \eta_{\mu\nu}-\frac{Q_\mu Q_\nu}{Q^2}
 -\frac{ih\mu}{Q^2}\epsilon_{\mu\nu\rho}Q^\rho
 \right].
 \label{eq:fourNewMCSProp}
\end{equation}
The longitudinal term drops out upon contraction with the currents,
whereas the parity-odd Chern--Simons term contributes to the exchange
amplitude.

The $t$- and $s$-channel contributions take the form
\begin{equation}
 \mathcal M_t=-e^2J_t^\mu\mathcal D_{\mu\nu}(Q_t)K_t^\nu,
 \qquad
 \mathcal M_s=+e^2J_s^\mu\mathcal D_{\mu\nu}(Q_s)K_s^\nu.
\end{equation}
Writing $\mathcal E=\epsilon_{\mu\nu\rho}
 p_1^\mu p_2^\nu p_3^\rho$, the required contractions are
\begin{equation}
 \begin{aligned}
 J_t\cdot K_t&=s-u,
 &\epsilon(J_t,K_t,Q_t)&=-4\mathcal E,\\
 J_s\cdot K_s&=u-t,
 &\epsilon(J_s,K_s,Q_s)&=-4\mathcal E.
 \end{aligned}
 \label{eq:fourNewContractions}
\end{equation}
The resulting stripped four-point amplitude is
\begin{equation}
 \mathcal M_4^{(1)}
 =e^2\left[
 \frac{u-s-4ih\mu\mathcal E/t}{t+\mu^2-i0}
 +\frac{u-t+4ih\mu\mathcal E/s}{s+\mu^2-i0}
 \right].
 \label{eq:fourNewVectorExchange}
\end{equation}
Compared with scalar exchange, the numerator is momentum dependent.
Its parity-odd contribution changes sign upon reversing the MCS
helicity $h$.

All four external particles still have spin zero and mass $m$, so
their Carrollian quantum numbers are those in
\eqref{eq:fourNewWeights}. The corresponding transform is
\begin{align}
 \mathcal G_4^{(1)}
 ={}&\mathcal N_4^{(1)}\int_0^\infty\prod_{i=1}^4d\omega_i\,
 e^{i\sum_i\sigma_i(\omega_i+m)u_i}\nonumber\\
 &\times(2\pi)^3\delta^{(3)}(p_1+p_2-p_3-p_4)
 \mathcal M_4^{(1)}(p_i),
 \qquad\boldsymbol\sigma=(-,-,+,+).
 \label{eq:fourNewVectorTransform}
\end{align}
The momentum-conservation constraints and the residual integration
measure are unchanged from the scalar example. Besides the
Mandelstam invariants in \eqref{eq:fourNewMandelQ}, the parity-odd
numerator requires
\begin{equation}
 \mathcal E(q)
 =\frac{4(1-x)}x\,q\bigl[m^2+(1-x)q^2\bigr].
 \label{eq:fourNewEpsilonQ}
\end{equation}
Thus the remaining one-dimensional integral contains the kernel
\begin{equation}
 \begin{aligned}
 \mathcal R_1(q,x)
 ={}&\frac{u(q)-s(q)-4ih\mu\mathcal E(q)/t(q)}
 {t(q)+\mu^2-i0}\\[2pt]
 &+\frac{u(q)-t(q)+4ih\mu\mathcal E(q)/s(q)}
 {s(q)+\mu^2-i0}.
 \end{aligned}
 \label{eq:fourNewVectorKernel}
\end{equation}
The Carrollian four-point correlator becomes
\begin{equation}
 \mathcal G_4^{(1)}
 =\widetilde{\mathcal N}_4^{(1)}e^2
 \frac{x\,e^{-mu_{12}c_{12}+mu_{34}c_{34}}}
 {S_{12}^2S_{34}^2}
 \int dq\,e^{iq\mathcal T}\mathcal R_1(q,x).
 \label{eq:fourNewVectorReduced}
\end{equation}
The dependence on the spin-one interaction is fully contained in
$\mathcal R_1(q,x)$, while the external Carrollian prefactor is
identical to that of the scalar-exchange example.

\paragraph{What is fixed by global Carrollian symmetry?}

For clarity, we can now separate the consequences of symmetry
from the interaction-dependent information in the two examples.
The global conformal Carroll transformations act on the cylinder as
$\delta\phi=f(\phi)$ and $\delta u=uf'(\phi)+g(\phi)$, where
$f,g\in\mathrm{span}\{1,e^{i\phi},e^{-i\phi}\}$. Their action on the
pairwise quantities satisfies
\begin{equation}
 \delta\log S_{ij}=\frac12(f'_i+f'_j),\qquad
 \delta(u_{ij}c_{ij})=u_if''_i+u_jf''_j+g'_i+g'_j.
 \label{eq:fourNewWardIdentities}
\end{equation}
In the combinations defined in \eqref{eq:fourNewCrossRatios},
the contributions from the individual insertion points cancel,
so that
\begin{equation}
 \delta x=\delta\mathcal T=0
 \qquad\text{for }L_0,L_{\pm1},M_0,M_{\pm1}.
 \label{eq:fourNewInvariance}
\end{equation}
For the external dimensions and boost charges
\eqref{eq:fourNewWeights}, the six global Ward identities
fix the covariant prefactor, while leaving an arbitrary function
of the two invariants,
\begin{equation}
 \mathcal G_4
 =\frac{e^{-mu_{12}c_{12}+mu_{34}c_{34}}}
 {S_{12}^2S_{34}^2}\,\mathcal F(x,\mathcal T).
 \label{eq:fourNewGeneralWardForm}
\end{equation}
The spin-zero and spin-one examples both take this form, but
produce different functions $\mathcal F$ through
\eqref{eq:fourNewScalarReduced} and
\eqref{eq:fourNewVectorReduced}. In the scalar theory the dynamics
enter through the three scalar exchange poles; in the MCS theory
they enter through conserved-current numerators, massive vector
exchange and the parity-odd Chern--Simons structure. Thus the
spin of the exchanged particle does not alter the symmetry-fixed
prefactor, but determines part of the function of cross-ratios.
A systematic analysis of
the analytic properties of the unevaluated $q$-integrals, and
their potential decomposition into Carrollian exchange blocks
is left for future work.

\section{Discussion}
\label{sec:discussion}

In this work, we have incorporated massive fields in Carrollian holography. A central result of our analysis is that
Carrollian primary representations with non-vanishing boost charge
are indispensable for describing massive particles in the bulk.
For a massive field of mass $m$ and  spin $s$, we construct
two sets of Carrollian primary operators, $\mathcal O^\pm_{\Delta,\xi}$,
associated with the positive- and negative-frequency sectors.
Their quantum numbers are determined by the bulk mass and spin as
\begin{equation}
 (\Delta_\sigma,\xi_\sigma)
 =(1-\sigma s,-\sigma m),
 \qquad \sigma=\pm1.
\end{equation}
These relations follow from the explicit construction of the
primary operators as integral transforms of momentum-space
creation and annihilation operators, and can alternatively be
obtained by matching the Casimir invariants of the global
conformal Carroll and Poincar\'e algebras. The resulting dictionary allows scattering amplitudes involving
massive particles to be expressed as correlation functions of
Carrollian primaries. We illustrated this relation through
several cubic interactions, involving massive scalars and
topologically massive gauge and gravity theories.
In each case, the quantum numbers fixed by the bulk
representations reproduce the coordinate dependence dictated
by the global Carrollian Ward identities, with the dynamical
information entering through the corresponding three-point
coefficients. We also considered four-point amplitudes arising
from an exchange interaction, mediated by a scalar and a gauge boson. Unlike the
three-point case, where momentum conservation generically fixes
all external frequency variables, four-point amplitudes leave
one frequency integration undetermined. The resulting
correlators take the general form of a symmetry-fixed
covariant prefactor multiplying an arbitrary function
$\mathcal F(x,\mathcal T)$ of two independent cross-ratios,
which are invariant under the six global Carrollian generators.
The two exchange diagrams contribute differently
to this function, demonstrating how bulk scattering dynamics
is encoded in Carrollian correlators beyond the constraints
of global symmetry. This provides a natural starting point
for developing a Carrollian bootstrap program in which the constraints arising from the Carrollian CFTs could restrict the space of scattering amplitudes in the bulk \footnote{A bootstrap for bms$_3$ invariant field theories have been discussed in \cite{Bagchi:2016geg,Bagchi:2017cpu}}. It would also very useful to explore the relation between
the present framework and on-shell methods for scattering amplitudes
in three dimensions, particularly spinor-helicity techniques and how it can be combined with the coventional bootstrap methods of a CFT.

An interesting feature of the massive spinning representations
constructed here is the appearance of negative Carrollian scaling
dimensions. For instance, the positive-helicity massive graviton
in TMG carries $\Delta_+=-1$, while its negative-frequency
counterpart has $\Delta_-=3$. These values follow from matching
the Poincar\'e Casimirs with those of the global conformal
Carroll algebra. In an ordinary unitary two-dimensional CFT,
the positivity of scaling dimensions follows from radial
quantisation, the state--operator correspondence and the
positivity of descendant norms. However, the conventional
notion of radial quantisation is no longer available on the
Carrollian null boundary. Consequently, the usual
state--operator correspondence and the associated
Hermiticity conditions cannot be assumed a priori.
Our construction relies on the transformation laws of
Carrollian primary operators and does not require a
particular Hilbert-space realisation. The appearance
of negative scaling dimensions therefore does not,
by itself, imply an inconsistency with the unitarity
of the underlying massive bulk theory. Understanding
the appropriate notion of state--operator correspondence
in Carrollian field theories, and whether unitarity
imposes any bounds on their scaling dimensions,
remains an important open question.

An important feature of the present construction is that the
amplitude dictionary is independent of the perturbative order
of the bulk scattering amplitudes. Consequently, quantum
corrections can be incorporated by applying the same integral
transformation to loop-corrected scattering amplitudes, subject
to an appropriate regularisation and analytic continuation.
At three points, global Carrollian symmetry continues to fix
the coordinate dependence of the correlators, while quantum
corrections modify the three-point coefficients and, through
mass renormalisation, the associated boost charges. Interestingly,
the scaling dimensions remain unchanged as long as the physical
helicities of the external particles are preserved. At four
points and beyond, quantum corrections also modify the dynamical
functions of the Carrollian cross-ratios, introducing the analytic
structure associated with scattering thresholds and intermediate
states. Understanding these effects directly from the perspective
of Carrollian field theory would provide a further test of the
correspondence.

An important question that remains to be addressed concerns
the geometric interpretation of the massive Carrollian primary
operators constructed in this work.A potentially useful perspective on this question is provided
by twistor geometry. The relation between twistor space,
complexified null infinity and Carrollian amplitudes has
recently been explored in the context of massless scattering
in four dimensions \cite{Mason:2023mti,Donnay:2024qwq}.
An intriguing feature of the complex momentum parametrisation
employed in the present work is that a massive on-shell momentum
admits two distinct complex null directions orthogonal to it.
These directions also provide the natural building blocks
for the helicity polarisation tensors of massive spinning
particles. It would therefore be interesting to investigate
whether the twistor description of 
Minkowski spacetime provides a geometric interpretation of
this parametrisation and its relation to complexified null
infinity. Such a formulation may also shed light on how
massive scattering data, conventionally associated with
timelike infinity, are encoded in Carrollian correlation
functions at null infinity.

\section*{Acknowledgements}

The author would like to thank Arjun Bagchi, Shamik Banerjee
and Sharang Rajesh Iyer for valuable discussions. The author
is grateful to IIT Kanpur, ICTS Bengaluru and IISc Bengaluru
for their hospitality during the final stages of this work
and for the opportunity to present these results in their
respective seminar series. The author also thanks the seminar
participants for their questions and comments. During the course of this project the author was supported by a SERB-funded project
entitled ``Scattering Amplitudes and Flat Space Holography''
at NISER, Bhubaneswar, an FNRS grant through the project PDR/OL C62/5 “Black hole horizons: away from
conformality” (2022-2025) and a grant from the International Solvay Institute.

A model of ChatGPT was used to verify the equations and refine the manuscript's typesetting. The author remains solely responsible for the validity of the final results.

\bibliographystyle{JHEP}
\bibliography{flat}

\end{document}